\documentclass[
  aps,
  prl,
  twocolumn,
  superscriptaddress,
  amsmath,
  amssymb,
  nofootinbib,
  floatfix,
  longbibliography,
  10pt
]{revtex4-2}
\usepackage[dvipsnames]{xcolor}
\usepackage{amsmath}
\usepackage{braket}
\usepackage{amssymb,mathtools}
\DeclarePairedDelimiter{\abs}{\lvert}{\rvert}
\newcommand{\mel}[3]{\langle#1|#2|#3\rangle}
\newcommand{\ketbra}[2]{|#1\rangle\langle#2|}
\DeclareMathOperator{\tr}{tr}
\usepackage{amsthm}
\usepackage{enumerate}
\usepackage{microtype}
\usepackage{tikz}
\usetikzlibrary{arrows.meta,patterns.meta,decorations.markings}
\definecolor{MplBlue}{HTML}{1F77B4}
\definecolor{MplRed}{HTML}{D62728}
\definecolor{MplPurple}{HTML}{9467BD}
\colorlet{StripBlue}{MplBlue!35}
\colorlet{StripRed}{MplRed!25}
\colorlet{StripInk}{MplRed}
\colorlet{OverlapInk}{MplPurple!78}
\tikzset{
  solid strip/.style={fill=StripBlue},
  hatched strip/.style={fill=StripRed,postaction={pattern={Lines[angle=45,distance=6pt,line width=0.45pt]},pattern color=StripInk}},
  overlap/.style={fill=OverlapInk},
  lattice grid/.style={draw=black,draw opacity=0.20,line width=0.35pt},
  support line/.style={draw=black,line width=1.1pt},
}
\theoremstyle{plain}
\newtheorem{thm}{Theorem}
\newtheorem{cor}[thm]{Corollary}
\newtheorem{pro}[thm]{Proposition}
\newtheorem{definition}{Definition}
\newtheorem{slem}{Lemma}
\newtheorem{sthm}[slem]{Theorem}
\newtheorem{scor}[slem]{Corollary}
\newtheorem{sdefinition}[slem]{Definition}

\newcommand{\mC}{\mathcal{C}}
\newcommand{\mE}{\mathcal{E}}
\newcommand{\mH}{\mathcal{H}}
\newcommand{\mM}{\mathcal{M}}
\newcommand{\mR}{\mathcal{R}}
\newcommand{\mbC}{\mathbb{C}}
\newcommand{\mbZ}{\mathbb{Z}}
\newcommand{\ve}{\varepsilon}
\DeclareMathOperator{\supp}{supp}

\newcommand{\BK}{Bravyi--K\"onig}

\newcommand{\gc}[2]{[#1,#2]}

\newcommand{\thrm}[1]{\hyperref[thrm:#1]{Theorem~\ref*{thrm:#1}}}
\newcommand{\lemm}[1]{\hyperref[lemm:#1]{Lemma~\ref*{lemm:#1}}}
\newcommand{\prop}[1]{\hyperref[prop:#1]{Proposition~\ref*{prop:#1}}}
\newcommand{\corr}[1]{\hyperref[corr:#1]{Corollary~\ref*{corr:#1}}}

\usepackage[hypertexnames=false]{hyperref}
\hypersetup{
    pdfstartview={FitH},
    colorlinks=true, 
    linkcolor=Violet, 
    citecolor=OliveGreen, 
    urlcolor=Magenta 
}
\usepackage{cleveref}
\crefname{section}{Appendix}{Appendices}
\crefname{subsection}{Appendix}{Appendices}
\crefname{thm}{Theorem}{Theorems}
\crefname{figure}{FIG.}{FIGs.}
\Crefname{figure}{FIG.}{FIGs.}

\crefname{equation}{Eq.}{Eqs.}
\Crefname{equation}{Eq.}{Eqs.}
\begin{document}

\makeatletter
\def\paragraph{\@startsection{paragraph}{4}{\parindent}{\z@}{-0.01pt}{\normalfont\normalsize\itshape}}
\makeatother
\newcommand{\papertitle}{Fundamental limits on locality-preserving logical gates of quantum codes}

\title{\papertitle}

\author{Koki Ehara}
\email{kokieha0331@g.ecc.u-tokyo.ac.jp}
\affiliation{Department of Basic Science, The University of Tokyo, Tokyo, Japan}
\author{Junichi Haruna}
\email{j.haruna1111@gmail.com}
\affiliation{Graduate School of Informatics, Kyoto University, Sakyo-ku, Kyoto, 606-8501, Japan}
\affiliation{Center for Quantum Information and Quantum Biology, University of Osaka, Japan}

\begin{abstract}
For every quantum code on a finite-dimensional Hilbert space, we show that locality-preserving logical gates belong to a Clifford hierarchy where the Pauli group is replaced by the logical actions of transversal gates.
Such a gate belongs to the $m$th level when any $m$ transversal gates can be supported on sets whose neighborhoods intersect in a correctable set.
In $D$ dimensions, a counterpart of the cleaning lemma restricts these gates to the $D$th level, which generalizes the Bravyi--K\"onig theorem.
We demonstrate restrictions on gates and circuit depths in non-Abelian topological codes.
\end{abstract}

\maketitle

\paragraph{Introduction.}---%
Fault-tolerant logical gates are essential for quantum computation with quantum error-correcting codes~\cite{Shor1996FT,Preskill1998}.
The simplest examples are transversal gates~\cite{Gottesman1998,EharaHarunaStructure2026}, which are tensor products of single-site unitaries.
A larger class consists of locality-preserving gates, which enlarge the support of every operator by a bounded distance.
This class includes local circuits of constant depth and still keeps every physical error within a bounded region.
Such gates have been constructed in various codes~\cite{Bombin2015,Yoshida2015,GolowichLin2025,HsinKobayashiZhu2024,KobayashiBarkeshli2026,HsinKobayashiWang2026,HsinKobayashiZhu2026Classifying} (see Ref.~\cite{CampbellTerhalVuillot2017} for a review).

However, the computational power of these gates is limited by the properties of the code.
While the Eastin--Knill theorem~\cite{Eastin_2009} excludes a universal set of transversal gates for any quantum code that detects single-site errors, the \BK{} theorem~\cite{BravyiKonig2013} gives a sharper restriction that covers locality-preserving gates.
For Pauli stabilizer codes with local generators in $D$ spatial dimensions, it restricts these gates to the $D$th level of the Clifford hierarchy~\cite{GottesmanChuang1999,CGK2017}.
This theorem has been extended within Pauli stabilizer and subsystem codes~\cite{Pastawski_2015,Webster_2018,JochymOConnor2018,CreeDolevCalveraWilliamson2021,FuZhengLiLiu2025,LuFuLiu2026,LuDing2026}.

Recently, two-dimensional non-Abelian topological codes, which lie outside the class of Pauli stabilizer codes, have been shown to circumvent the restriction of the \BK{} theorem~\cite{HsinKobayashi2025,LiSong2026,FechisinEtAl2026,LiSongMatteiManjunathTiwariEllison2026}.
For example, quantum double models~\cite{Kitaev2003} with boundaries implement arbitrary reversible classical gates, such as the Toffoli gate, transversally~\cite{manjunath2026universalquantumcomputationgroup}.
Similarly, the quantum double model of $D_4^{k-1}\times\mbZ_2$ with boundaries~\cite{WarmanSchaferNameki2026} implements the multi-controlled $Z$ gate $C^{k-1}Z$, which belongs to the $k$th level of the Clifford hierarchy, transversally on $k$ logical qubits.

A natural question is how locality-preserving gates are limited beyond Pauli stabilizer codes.
For two-dimensional topological codes on closed or punctured surfaces, the anyon model constrains these gates~\cite{Beverland_2016}.
For example, they belong to the logical Pauli group for Ising anyons, and they are trivial when the braiding of the anyons is universal.
This analysis is restricted to two dimensions and to surfaces without boundaries at which anyons condense, whereas the two codes above have such boundaries.
The limits for these codes, and for general quantum codes, thus remain open.

In this work, we establish fundamental limits on the locality-preserving logical gates of quantum codes on a finite-dimensional Hilbert space.
Our main result is a relative Clifford hierarchy bound (\thrm{level}), which restricts every locality-preserving gate to the $m$th level of this hierarchy when any $m$ transversal gates can be supported on sets whose neighborhoods intersect in a correctable set.
This hierarchy is obtained from the standard Clifford hierarchy by replacing the Pauli group with a group $\mR$ formed by the logical actions of transversal gates.

We also give a sufficient condition for this bound, which we call a cleaning sequence (\corr{partition}).
It requires that the transversal gates satisfy a counterpart of the cleaning lemma~\cite{BravyiTerhal2009} for $m$ sets of sites.
For Pauli stabilizer codes on a $D$-dimensional lattice, this condition holds with $m=D$, and the bound reduces to the \BK{} theorem (\corr{bk}).
We demonstrate how our results restrict locality-preserving gates in quantum double models on the $D$-dimensional torus and in two-dimensional non-Abelian codes with boundaries.
The full proofs are given in the Supplemental Material~\cite{SupplementalMaterialLP}.

\paragraph{Setup.}---%
We consider a finite number of qudits, which we also call sites, where the qudit at the site $p$ has a finite-dimensional Hilbert space $\mH^{(p)}$.
We write $d(p,q)$ for the distance between the sites $p$ and $q$, which may be any metric on the set of sites.
The physical Hilbert space is the tensor product $\mH_{\rm p}\coloneqq\bigotimes_p\mH^{(p)}$ over all sites.
The code space is a subspace $\mH_{\rm c}\subseteq\mH_{\rm p}$ of dimension at least two.
The \emph{encoding map} $J\colon\mH\to\mH_{\rm p}$ is an isometry from the logical Hilbert space $\mH$ to $\mH_{\rm p}$ with image $\mH_{\rm c}$, so that $JJ^\dagger$ is the orthogonal projector onto $\mH_{\rm c}$.

An operator $O$ on $\mH_{\rm p}$ is \emph{supported} on a set $S$ of sites if it has the form $O_S\otimes I$, where $O_S$ acts on $\bigotimes_{p\in S}\mH^{(p)}$ and $I$ is the identity on the remaining sites.
The \emph{support} $\supp O$ is the smallest set of sites on which $O$ is supported.
A set $S$ of sites is \emph{correctable} if every operator $O$ supported on $S$ satisfies
\begin{align}
 J^\dagger OJ=c\,I
\end{align}
with a complex number $c$.
By the Knill--Laflamme condition~\cite{KnillLaflamme1997}, this is equivalent to the existence of a recovery map for the erasure of all qudits in $S$.

A unitary $U$ on $\mH_{\rm p}$ is \emph{code-preserving} if it maps $\mH_{\rm c}$ onto itself, which holds exactly when $U$ commutes with $JJ^\dagger$.
Its \emph{logical action} is the unitary $\overline U\coloneqq J^\dagger UJ$ on $\mH$.
For $\ve\ge0$, the \emph{closed $\ve$-neighborhood} of a set $S$ is the set of sites
\begin{align}
 N_\ve(S)\coloneqq\{q \mid d(q,p)\le\ve\ \text{for some}\ p\in S\}.
\end{align}
The \emph{spread} of a unitary $U$ is the smallest $s\ge0$ such that every operator $O$ on $\mH_{\rm p}$ satisfies
\begin{align}
 \begin{cases}
  \supp(UOU^\dagger)\subseteq N_s(\supp O),\\
  \supp(U^\dagger OU)\subseteq N_s(\supp O).
 \end{cases}
 \label{eq:spread}
\end{align}
We call a code-preserving unitary whose spread is small compared with the size of the system a \emph{locality-preserving gate}.
A unitary $P$ is \emph{transversal} if it is a tensor product $P=\bigotimes_p P_p$ of single-site unitaries $P_p$, and such a unitary has spread $0$.

\paragraph{Commutators with transversal unitaries.}---%
We study how the transversal unitaries of a code restrict its locality-preserving gates.
Our argument follows the idea of the proof of the \BK{} theorem~\cite{BravyiKonig2013}, which we summarize as follows.
We repeatedly take the group commutator of a locality-preserving gate with logical Pauli operators, which are transversal unitaries.
Each commutator shrinks the support to its intersection with a neighborhood of the support of the transversal unitary.
After sufficiently many steps, the support becomes a correctable set.
The resulting commutator then acts on the logical space as a scalar, which bounds the level of the logical gate in the Clifford hierarchy.

In the following, we show how this idea generalizes to the setup above, where the Pauli operators are replaced by general transversal unitaries.
We write $\gc UV\coloneqq UVU^\dagger V^\dagger$ for the group commutator of unitaries $U$ and $V$.

We first consider a single commutator.
Let $U$ be a unitary with spread at most $s$, and let $P$ be a transversal unitary.
The support of their commutator satisfies
\begin{align}
 \supp\gc UP\subseteq\supp U\cap N_s(\supp P).
 \label{eq:stepsupp}
\end{align}
This inclusion follows from the two expressions
\begin{align}
 \gc UP=U(PU^\dagger P^\dagger)=(UPU^\dagger)P^\dagger.
 \label{eq:step}
\end{align}
In the first expression, $PU^\dagger P^\dagger$ is supported on $\supp U$ since $P$ is transversal, which gives $\supp\gc UP\subseteq\supp U$.
In the second expression, $UPU^\dagger$ is supported on $N_s(\supp P)$ since $U$ has spread at most $s$, which gives $\supp\gc UP\subseteq N_s(\supp P)$.
If $\supp U\cap\supp P=\emptyset$, then $U$ and $P$ commute, and $\gc UP=I$.

A unitary $V$ and $V^\dagger$ have the same spread, and a product $V_1V_2$ of unitaries with spreads at most $s_1$ and $s_2$ has spread at most $s_1+s_2$.
Since $P$ has spread $0$, the commutator $\gc UP=UPU^\dagger P^\dagger$ has spread at most $s+0+s+0=2s$.
A commutator with a transversal unitary thus restricts the support to an intersection and doubles the bound on the spread.

We now iterate this step.
Let $U$ be a code-preserving unitary with spread at most $s$, and let $P_1,\dots,P_m$ be code-preserving transversal unitaries.
We define the nested commutators $U_j$ for $1\le j\le m$ by
\begin{align}
 U_j\coloneqq\gc{U_{j-1}}{P_j},
 \label{eq:nested}
\end{align}
where $U_0\coloneqq U$.
The unitary $U_m$ is the $m$-fold group commutator of $U$ with $P_1,\dots,P_m$.

\begin{figure}[t]
\centering
\begin{tikzpicture}[x=0.074\columnwidth,y=0.074\columnwidth,
  every node/.style={font=\small}]
  \path[solid strip] (0,3) rectangle (12,5);
  \path[hatched strip] (4,0) rectangle (8,8);
  \path[overlap] (4,3) rectangle (8,5);
  \draw[lattice grid] (0,0) grid[step=1] (12,8);
  \draw[line width=0.6pt] (4,3) rectangle (8,5);
  \draw[support line] (0,4) -- (12,4);
  \draw[support line] (6,0) -- (6,8);
  \node[anchor=west] at (12,4) {$P_1$};
  \node[anchor=south] at (6,8) {$P_2$};
  \node[anchor=south west,inner sep=1.5pt,fill=StripBlue] at (0.15,4.05) {$N_s(\supp P_1)$};
  \node[anchor=north west,inner sep=1.5pt,fill=StripRed] at (6.1,7.9) {$N_{2s}(\supp P_2)$};
  \node[text=black,fill=OverlapInk,inner sep=1pt] at (5,4.5) {$S_2$};
  \draw[{Bar[width=3pt]}-{Bar[width=3pt]},line width=0.4pt] (10.6,4) -- node[right=1pt] {$s$} (10.6,5);
  \draw[{Bar[width=3pt]}-{Bar[width=3pt]},line width=0.4pt] (6,-0.6) -- node[below=1pt] {$2s$} (8,-0.6);
\end{tikzpicture}
\caption{Sets of \prop{main} for two transversal unitaries $P_1$ and $P_2$ supported on a horizontal and a vertical path of a square lattice. The neighborhoods $N_s(\supp P_1)$ (solid) and $N_{2s}(\supp P_2)$ (hatched) intersect in the dark rectangle $S_2$.}
\label{fig:regions}
\end{figure}
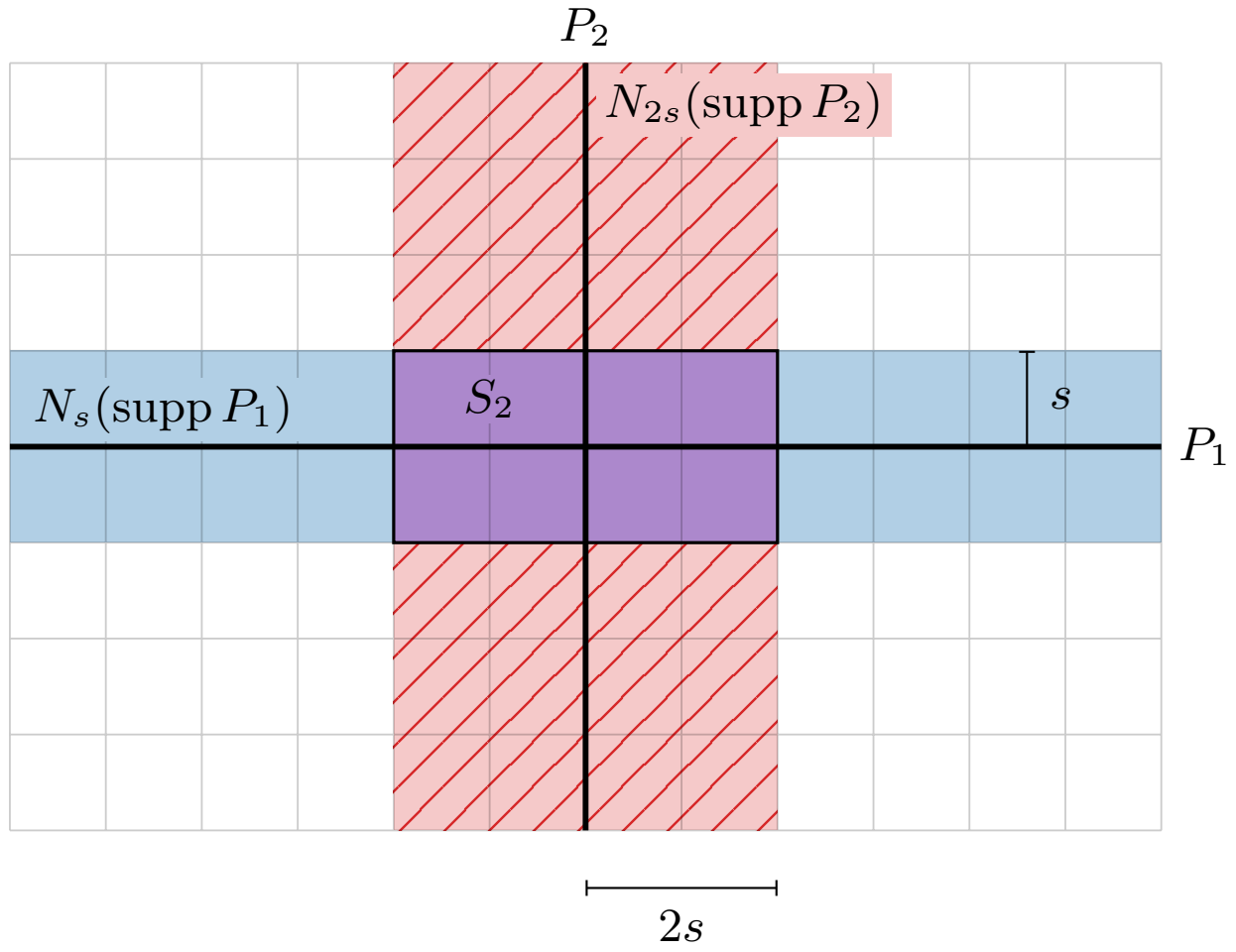

We next bound the support of $U_j$.
Each commutator doubles the bound on the spread, and $U_{j-1}$ has spread at most $2^{j-1}s$.
Applying the inclusion~\eqref{eq:stepsupp} to $U_{j-1}$ and $P_j$, we obtain
\begin{align}
 \supp U_j\subseteq\supp U_{j-1}\cap N_{2^{j-1}s}(\supp P_j).
 \label{eq:nestsupp}
\end{align}
We accordingly define sets $S_j$ of sites for $1\le j\le m$ by
\begin{align}
 S_j\coloneqq S_{j-1}\cap N_{2^{j-1}s}(\supp P_j),
 \label{eq:regions}
\end{align}
where $S_0$ is the set of all sites (see Fig.~\ref{fig:regions} for $m=2$).

Since $S_0$ is the set of all sites, $U_0$ is supported on $S_0$, and if $U_{j-1}$ is supported on $S_{j-1}$, the inclusion~\eqref{eq:nestsupp} shows that $U_j$ is supported on $S_j$.
By induction on $j$, we obtain the following proposition.

\begin{pro}[Support of nested commutators]
\label{prop:main}
The nested commutator $U_m$ is supported on $S_m$, that is,
\begin{align}
 \supp U_m\subseteq S_m=\bigcap_{j=1}^mN_{2^{j-1}s}(\supp P_j).
\end{align}
\end{pro}

We next turn to the logical action of the nested commutators.
Products and Hermitian conjugates of code-preserving unitaries are code-preserving, with $\overline{VW}=\overline V\,\overline W$ and $\overline{V^\dagger}=\overline V^\dagger$.
Each $U_j$ is therefore code-preserving, and its logical action is
\begin{align}
 \overline{U_j}=\gc{\overline{U_{j-1}}}{\overline{P_j}}.
\end{align}
By \prop{main}, $U_m$ is supported on $S_m$, and its logical action is a scalar if $S_m$ is correctable.
Furthermore, if $S_{m-1}\cap\supp P_m=\emptyset$, then $U_{m-1}$ and $P_m$ have disjoint supports, and $U_m=I$.
We thus obtain the following corollary.

\begin{cor}[Logical action of nested commutators]
\label{corr:scalar}
The logical action $\overline{U_m}$ is the $m$-fold group commutator of $\overline U$ with $\overline{P_1},\dots,\overline{P_m}$, and it satisfies the following.
\begin{enumerate}[\upshape (a)]
\item If $S_m$ is correctable, then $\overline{U_m}=cI$ with $\abs{c}=1$.
\item If $S_{m-1}\cap\supp P_m=\emptyset$, then $\overline{U_m}=I$.
\end{enumerate}
\end{cor}

\paragraph{Relative Clifford hierarchy bound.}---%
We have shown that the commutators of $U$ with transversal unitaries have smaller supports, and that the logical action of the $m$-fold commutator is a scalar if the resulting set $S_m$ is correctable (\corr{scalar}).
For Pauli stabilizer codes, the number $m$ of commutators with Pauli operators taken to reach a scalar is the level of $\overline U$ in the Clifford hierarchy.
In the general setup, counting the commutators with transversal unitaries in the same way naturally leads to a Clifford hierarchy relative to their logical actions, which we define as follows.

\begin{definition}[Relative Clifford hierarchy]
\label{deff:hier}
Let $\mR$ be a subgroup of the unitary group of $\mH$, which we call the \emph{reference group}.
We set $\mC_0(\mR)\coloneqq\{cI \mid \abs{c}=1\}$ and, for $m\ge1$,
\begin{equation}
 \mC_m(\mR)\coloneqq\{V \mid \gc Vr\in\mC_{m-1}(\mR)\ \text{for all}\ r\in\mR\}.
\end{equation}
We call $\mC_m(\mR)$ the $m$th level of the \emph{relative Clifford hierarchy} of $\mR$.
\end{definition}

When $\mR$ is the Pauli group, $\mC_m(\mR)$ is the $m$th level of the Clifford hierarchy~\cite{GottesmanChuang1999}.
By definition, a unitary $V$ belongs to $\mC_m(\mR)$ exactly when the $m$-fold group commutator $\gc{\cdots\gc{\gc V{r_1}}{r_2}\cdots}{r_m}$ is a scalar for all $r_1,\dots,r_m\in\mR$.

We now apply \corr{scalar} to this condition.
Let $U$ be a code-preserving unitary with spread at most $s$, and let $r_1,\dots,r_m\in\mR$.
We call a code-preserving transversal unitary $P$ with $\overline P=r$ a \emph{transversal implementation} of $r$.
Suppose that $r_1,\dots,r_m$ have transversal implementations $P_1,\dots,P_m$ for which $S_m$ is correctable.
By \corr{scalar}, the $m$-fold group commutator
\begin{equation}
 \gc{\cdots\gc{\overline U}{r_1}\cdots}{r_m}=\overline{U_m}
\end{equation}
is then a scalar.
When such implementations exist for all $r_1,\dots,r_m\in\mR$, we obtain $\overline U\in\mC_m(\mR)$, which is our main theorem.

\begin{thm}[Relative Clifford hierarchy bound]
\label{thrm:level}
Let $m\ge1$ and $s\ge0$.
Suppose that all $r_1,\dots,r_m\in\mR$ have transversal implementations $P_1,\dots,P_m$ such that the set
\begin{align}
 S_m=\bigcap_{j=1}^mN_{2^{j-1}s}(\supp P_j)
\end{align}
is correctable.
Then every code-preserving unitary $U$ with spread at most $s$ satisfies
\begin{align}
 \overline U\in\mC_m(\mR).
\end{align}
\end{thm}

\paragraph{Cleaning sequence as a sufficient condition.}---%
We now give a sufficient condition for the hypothesis of \thrm{level}.
For a Pauli stabilizer code on a $D$-dimensional lattice, the set of sites can be divided into $D+1$ correctable sets~\cite{BravyiKonig2013}, and the cleaning lemma~\cite{BravyiTerhal2009} gives every logical Pauli operator a transversal implementation supported away from any one of these sets.
When we take the $j$th logical Pauli operator away from the $j$th set for $j=1,\dots,D$, the $D$-fold commutator of a locality-preserving gate with these operators is supported on the $(D+1)$th set, which is correctable.

For a general code, we assume the existence of such transversal implementations in the following form.

\begin{definition}[Cleaning sequence]
\label{deff:cleanable}
A \emph{cleaning sequence} of length $m$ and spread $s$ for $\mR$ is a sequence $\Omega_1,\dots,\Omega_m$ of sets of sites that satisfies the following two conditions.
\begin{enumerate}[\upshape (a)]
\item The intersection $\Omega_1\cap\dots\cap \Omega_m$ is correctable.
\item For each $1\le j\le m$, every $r\in\mR$ has a transversal implementation $P_r$ with
\begin{align}
 N_{2^{j-1}s}(\supp P_r)\subseteq \Omega_j.
\end{align}
\end{enumerate}
\end{definition}

\begin{figure}[t]
\centering
\begin{tikzpicture}[x=0.062\columnwidth,y=0.062\columnwidth,
  every node/.style={font=\small}]
  \path[solid strip] (0,2) rectangle (12,4);
  \path[solid strip] (2,0) rectangle (4,12);
  \path[hatched strip] (0,6) rectangle (12,10);
  \path[hatched strip] (6,0) rectangle (10,12);
  \path[overlap] (2,6) rectangle (4,10);
  \path[overlap] (6,2) rectangle (10,4);
  \draw[lattice grid] (0,0) grid[step=1] (12,12);
  \draw[line width=0.6pt] (2,6) rectangle (4,10);
  \draw[line width=0.6pt] (6,2) rectangle (10,4);
  \draw[support line] (0,3) -- (12,3) (3,0) -- (3,12);
  \draw[support line] (0,8) -- (12,8) (8,0) -- (8,12);
  \node[anchor=north] at (3,0) {$Z(v_1)$};
  \node[anchor=north] at (8,0) {$Z(v_2)$};
  \node[anchor=east] at (0,3) {$Z(h_1)$};
  \node[anchor=east] at (0,8) {$Z(h_2)$};
  \node[anchor=south west,inner sep=1.5pt,fill=StripBlue] at (4.15,3.05) {$\Omega_1$};
  \node[anchor=north west,inner sep=1.5pt,fill=StripRed] at (8.1,11.9) {$\Omega_2$};
  \draw[{Bar[width=3pt]}-{Bar[width=3pt]},line width=0.4pt] (12.6,3) -- node[right=1pt] {$s$} (12.6,4);
  \draw[{Bar[width=3pt]}-{Bar[width=3pt]},line width=0.4pt] (12.6,8) -- node[right=1pt] {$2s$} (12.6,10);
\end{tikzpicture}
\caption{Cleaning sequence of length two for the toric code. The thick lines are the supports of the transversal implementations $Z(h_j)$ of $Z_1$ and $Z(v_j)$ of $Z_2$. The sets $\Omega_1$ (solid) and $\Omega_2$ (hatched) intersect in the two dark rectangles.}
\label{fig:cleaning}
\end{figure}
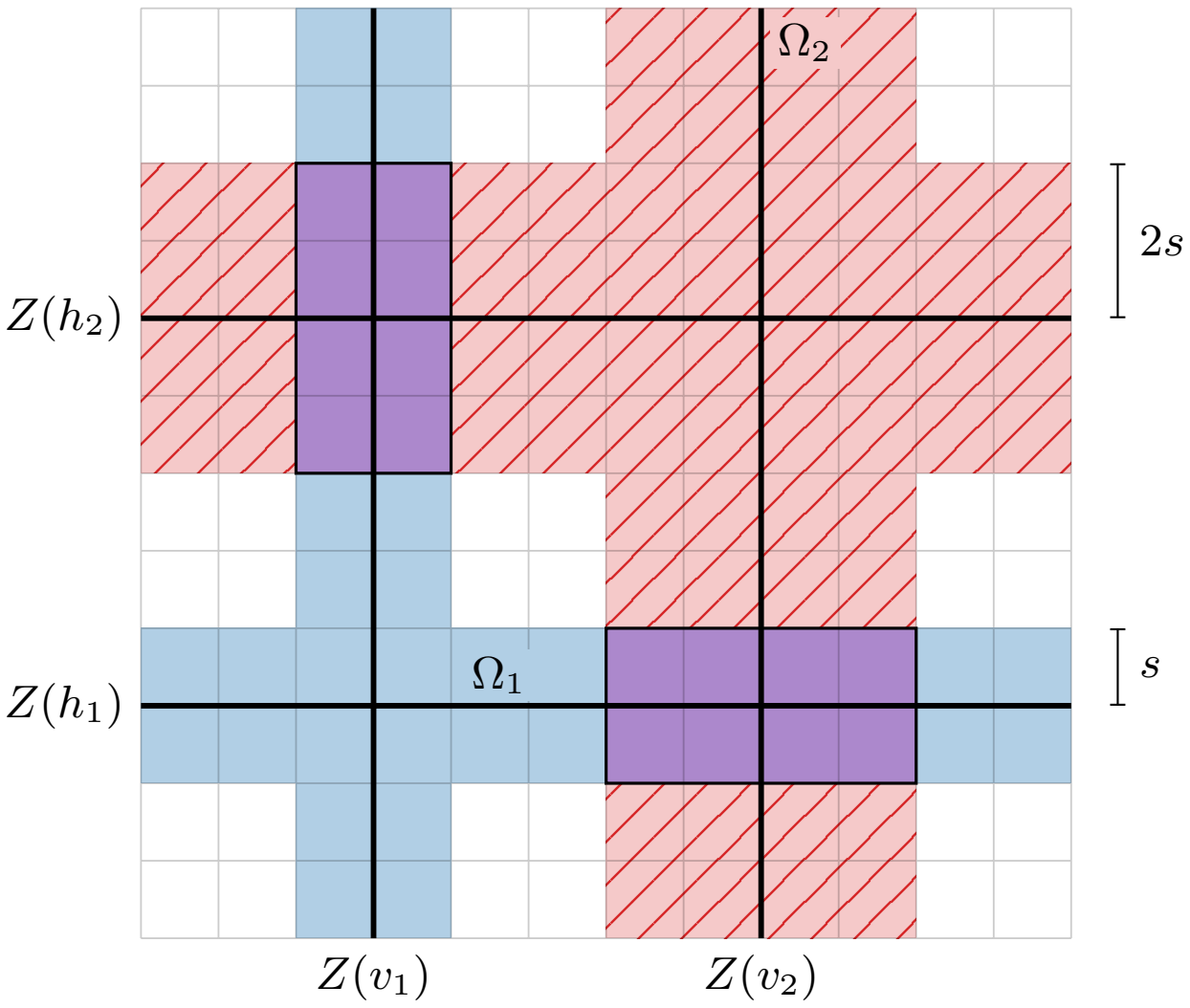

Figure~\ref{fig:cleaning} shows an example for the toric code on a torus of size $L\times L$, with $\mR=\langle Z_1,Z_2\rangle$ generated by the logical Pauli $Z$ operators.
For $j=1,2$, let $Z(h_j)$ and $Z(v_j)$ be transversal implementations of the logical $Z_1$ and $Z_2$ operators, supported on a horizontal line $h_j$ and a vertical line $v_j$ of sites, where the parallel lines are at distance greater than $3s$.
We define the sets
\begin{align}
 \Omega_j\coloneqq N_{2^{j-1}s}\bigl(\supp Z(h_j)\cup\supp Z(v_j)\bigr)
\end{align}
for $j=1,2$.
Condition (b) then holds, and the intersection $\Omega_1\cap\Omega_2$ consists of two rectangles and is correctable when $s$ is small compared with $L$.
The sets $\Omega_1$ and $\Omega_2$ thus form a cleaning sequence of length two and spread $s$ for $\mR$.

We now show that a cleaning sequence implies the hypothesis of \thrm{level}.
Let $\Omega_1,\dots,\Omega_m$ be a cleaning sequence of length $m$ and spread $s$ for $\mR$, and let $r_1,\dots,r_m\in\mR$.
By condition (b) with $r=r_j$, each $r_j$ has a transversal implementation $P_j$ with $N_{2^{j-1}s}(\supp P_j)\subseteq \Omega_j$.
The set $S_m$ of \thrm{level} then satisfies
\begin{align}
 S_m=\bigcap_{j=1}^mN_{2^{j-1}s}(\supp P_j)\subseteq \Omega_1\cap\dots\cap \Omega_m.
\end{align}
Since the right-hand side is correctable by condition (a), so is its subset $S_m$.
\thrm{level} then gives the following corollary.

\begin{cor}[Cleaning sequence as a sufficient condition]
\label{corr:partition}
Let $U$ be a code-preserving unitary with spread at most $s$.
If there exists a cleaning sequence of length $m$ and spread $s$ for $\mR$, then
\begin{align}
 \overline U\in\mC_m(\mR).
\end{align}
\end{cor}

For a Pauli stabilizer code on a $D$-dimensional lattice, the division into $D+1$ correctable sets above gives a cleaning sequence of length $D$ and spread $s$ for the logical Pauli group when $s$ is sufficiently small (Sec.~\ref{sec:bk-proof} of the Supplemental Material).
\corr{partition} then recovers the \BK{} bound.

\begin{cor}[\BK{} bound]
\label{corr:bk}
Consider a Pauli stabilizer code with code distance $d$ on a $D$-dimensional lattice whose stabilizer generators have diameter at most $\xi$ in the sense of Ref.~\cite{BravyiKonig2013}, and let $U$ be a code-preserving unitary with spread at most $s$.
If the lattice spacing, $\xi$, and $s$ are sufficiently small compared with $d^{1/D}$, then $\overline U$ belongs to the $D$th level of the Clifford hierarchy.
\end{cor}

\paragraph{Examples.}---%
We demonstrate how our bounds restrict locality-preserving gates in three examples of non-Abelian topological codes, namely quantum double models on the $D$-dimensional torus and two codes with boundaries in two dimensions.
The derivations are given in the Supplemental Material.

The first example is the quantum double model~\cite{Kitaev2003} of a finite group $G$ on the $D$-dimensional torus $(\mbZ_L)^D$.
Each edge has basis states $\ket{g}$ labeled by $g\in G$.
Two types of transversal gates preserve the code.
One applies $\ket{g}\mapsto\ket{zg}$ on each edge crossing a coordinate cut, where $z$ belongs to the center of $G$.
The other applies $\ket{g}\mapsto\chi(g)\ket{g}$ along a coordinate line around the torus, where $\chi$ is a one-dimensional character of $G$.
We let $\mR_G$ be the group generated by their logical actions.
When $L\ge(2^{D+1}-2)s+3D$, there is a cleaning sequence of length $D$ and spread $s$ for $\mR_G$, and \corr{partition} gives $\overline U\in\mC_D(\mR_G)$ for every code-preserving unitary $U$ with spread at most $s$ (\thrm{gauge}).
For $G=\mbZ_2$, $\mR_G$ is the logical Pauli group up to phases, and we recover the \BK{} bound for the toric code.

For $D=2$, the bound excludes a logical gate for the symmetry group $D_4$ of a square and the quaternion group $Q_8$.
The gate is $V\coloneqq I-2\ketbra{\psi_0}{\psi_0}$, where $\ket{\psi_0}$ is the logical basis state of the configuration with the group identity on every edge.
Its twofold commutator with two transversal gates has the eigenvalues $-1$ and $+1$, so that it is not a scalar and $V$ does not belong to $\mC_2(\mR_G)$.
When $L\ge6s+6$, the gate $V$ therefore cannot be implemented by a code-preserving unitary with spread at most $s$ (\corr{gauge-diag}).
For the toric code, in contrast, this commutator is the scalar $-I$, and $V$ is the controlled-$Z$ gate conjugated by $X_1X_2$, which belongs to the second level of the Clifford hierarchy.
This controlled-$Z$ gate has constant-depth implementations with two-qubit gates on paired qubits~\cite{BreuckmannBurton2024,QuintavalleWebsterVasmer2023,Holmes2026,SahayLongKhemani2026,EharaHarunaClassification2026}.

The second example is the quantum double model of $D_4^{k-1}\times\mbZ_2$ with boundaries on a square lattice of side length $L$~\cite{WarmanSchaferNameki2026}.
This code has $k\ge2$ logical qubits, and the gate $C^{k-1}Z$ has a transversal implementation.
On this code, every code-preserving unitary with spread less than $(L-2)/4$ maps each logical computational basis state to a computational basis state up to a phase (\thrm{wsn}).
Every gate that maps a basis state to a superposition, such as a logical Hadamard gate, therefore has spread at least $(L-2)/4$.
A circuit of depth $h$ whose gates are supported on sets of diameter at most $r$ has spread at most $hr$, which gives the depth bound $h\ge(L-2)/(4r)$ for these gates.

The third example is the coset surface code for the Toffoli gate~\cite{manjunath2026universalquantumcomputationgroup} on a lattice of size $L$, which has three logical qubits.
The gates $\mathrm{CCX}_{123}$, $\mathrm{CX}_{13}$, and $\mathrm{CX}_{23}$, whose target is the third qubit, have implementations of depth one.
The reverse gates $\mathrm{CX}_{31}$ and $\mathrm{CX}_{32}$, in contrast, cannot be implemented by a code-preserving unitary with spread less than $L-1$.
A circuit with gates of diameter at most $r$ therefore requires depth $h\ge(L-1)/r$ to implement either reverse gate or their product (\thrm{gsc}).

\paragraph{Summary and outlook.}---%
In this work, we have studied how transversal gates restrict the locality-preserving gates of a general quantum code on a finite-dimensional Hilbert space.
We have introduced a Clifford hierarchy relative to the group $\mR$ formed by the logical actions of transversal gates, and we have shown that every locality-preserving gate belongs to its $m$th level when any $m$ transversal gates can be supported on sets whose neighborhoods intersect in a correctable set.
We have also given a sufficient condition for this bound, a cleaning sequence for $\mR$, whose length replaces the spatial dimension in the \BK{} theorem.
Our results show that the fault-tolerant logical gates of a quantum code constrain one another, which suggests an internal consistency condition on the set of these gates.

It would be interesting to apply our bounds to other non-Abelian topological codes on a $D$-dimensional lattice~\cite{HsinKobayashiZhu2025SelfCorrecting,Kobayashi_2026,manjunath2026universalquantumcomputationgroup,LiSongMatteiManjunathTiwariEllison2026}, for which they may restrict locality-preserving gates to explicit levels of the standard Clifford hierarchy.
For non-Abelian quantum low-density parity-check codes~\cite{ZhuKobayashiHsin2026,ChristosLoKhemaniSahay2026,LiWeiHanLiu2026,ZhuTanKobayashiHsin2026}, which lack geometric locality, it is an open question how the code parameters determine the length of a cleaning sequence.
Beyond these applications, codes of finite size with a universal set of depth-one logical gates have been constructed~\cite{DuaHolmesGullansAlbert2026}.
However, it is unknown whether there exists a family of quantum codes with growing code distance whose locality-preserving gates form a universal gate set.
Our bounds provide a tool to address this question.

\paragraph{Acknowledgments.}---%
K.E. is supported by JST SPRING Grant No. JPMJSP2108 and JST NEXUS Grant No. JPMJNX26C2.
J.H. is supported by MEXT Quantum Leap Flagship Program (MEXT Q-LEAP) Grant No. JPMXS0120319794, JST COI-NEXT Grant No. JPMJPF2014, and JST CREST Grant No. JPMJCR24I3.
This work was also supported by JST CREST Grant No. JPMJCR23I3.

\paragraph{Use of AI tools.}---%
Anthropic models (Claude Opus 5.5 and Claude Fable 5.2) and OpenAI models (GPT-6 Astra, GPT-6.2 Astra, and GPT-6.3 Astra) were used in this work.
They assisted with deriving the proofs, formalizing some of them in Lean, checking calculations, searching the literature, and drafting and editing the manuscript.
The authors directed this work, verified all proofs and results themselves, and take responsibility for the final manuscript.

\bibliographystyle{my_apsrev}
\bibliography{references_lp}

\clearpage
\onecolumngrid
\begin{center}
{\Large\bfseries Supplemental Material for}\\[5pt]
{\large\bfseries \papertitle}
\end{center}
\begingroup
\makeatletter
\let\SMcontentsline\contentsline
\let\contentsline\@gobblefour
\addtocontents{toc}{\protect\let\protect\contentsline\protect\SMcontentsline}
\def\l@f@section{\addpenalty{\@secpenalty}}
\tableofcontents
\makeatother
\endgroup
\vspace{4ex}
\setcounter{secnumdepth}{2}
\setcounter{equation}{0}
\setcounter{figure}{0}
\setcounter{table}{0}
\renewcommand{\theequation}{S\arabic{equation}}
\renewcommand{\thefigure}{S\arabic{figure}}
\renewcommand{\thetable}{S\Roman{table}}

\section{Proofs of main results}
\label{sec:main-proof}

\subsection{Supports, neighborhoods, and spreads}
\label{sec:prelim}

In this subsection, we collect the basic properties of supports, neighborhoods, and spreads that we use in the proofs below.
Throughout, $S$ and $T$ denote sets of sites.

\begin{slem}[Supports]
\label{lemm:supp}
Let $O$, $O_1$, and $O_2$ be operators on $\mH_{\rm p}$.
\begin{enumerate}[\upshape (a)]
\item If $O$ is supported on $S$ and $S\subseteq T$, then $O$ is supported on $T$.
\item If $O_1$ and $O_2$ are supported on $S$, then $O_1O_2$ and $O_1^\dagger$ are supported on $S$.
\item If $O_1$ is supported on $S$, $O_2$ is supported on $T$, and $S\cap T=\emptyset$, then $O_1O_2=O_2O_1$. In particular, $\gc{O_1}{O_2}=I$ if $O_1$ and $O_2$ are unitary.
\item If $O$ is supported on $S$ and on $T$, then $O$ is supported on $S\cap T$.
\end{enumerate}
\end{slem}

\begin{proof}
(a)--(c) These statements follow directly from the definition.

(d) The operator $O$ acts as the identity on every site outside $S$ and on every site outside $T$, and hence on every site outside $S\cap T$.
\end{proof}

The neighborhoods are monotone and subadditive in the following sense.

\begin{slem}[Neighborhoods]
\label{lemm:nbhd}
Let $\ve,\ve'\ge0$.
\begin{enumerate}[\upshape (a)]
\item (Monotonicity) If $S\subseteq T$ and $\ve\le\ve'$, then $N_\ve(S)\subseteq N_{\ve'}(T)$.
\item (Subadditivity) $N_\ve(N_{\ve'}(S))\subseteq N_{\ve+\ve'}(S)$.
\end{enumerate}
\end{slem}

\begin{proof}
(a) A site $q\in N_\ve(S)$ satisfies $d(q,p)\le\ve\le\ve'$ for some $p\in S\subseteq T$, and thus $q\in N_{\ve'}(T)$.

(b) Let $q\in N_\ve(N_{\ve'}(S))$.
By the definition of the neighborhood, there are sites $q'\in N_{\ve'}(S)$ and $p\in S$ with $d(q,q')\le\ve$ and $d(q',p)\le\ve'$.
Since $d$ is a metric, the triangle inequality gives
\begin{equation}
 d(q,p)\le d(q,q')+d(q',p)\le\ve+\ve',
\end{equation}
and thus $q\in N_{\ve+\ve'}(S)$.
\end{proof}

We next prove the properties of spreads that we use in the proof of \prop{main}.

\begin{slem}[Spreads]
\label{lemm:spread}
Let $V_1$ and $V_2$ be unitaries with spreads at most $s_1$ and $s_2$, respectively.
\begin{enumerate}[\upshape (a)]
\item The unitary $V_1^\dagger$ has spread at most $s_1$.
\item If an operator $O$ is supported on $S$, then $V_1OV_1^\dagger$ and $V_1^\dagger OV_1$ are supported on $N_{s_1}(S)$.
\item The product $V_1V_2$ has spread at most $s_1+s_2$.
\item If a unitary $P$ is transversal and $O$ is supported on $S$, then $POP^\dagger$ and $P^\dagger OP$ are supported on $S$. In particular, $P$ has spread $0$.
\end{enumerate}
\end{slem}

\begin{proof}
(a) This statement follows directly from the definition of the spread in \cref{eq:spread}.

(b) The definition of the spread and \lemm{nbhd}(a) give
\begin{equation}
 \supp(V_1OV_1^\dagger)\subseteq N_{s_1}(\supp O)\subseteq N_{s_1}(S).
\end{equation}
The same argument applies to $V_1^\dagger OV_1$.
Both operators are therefore supported on $N_{s_1}(S)$.

(c) Let $O$ be an operator.
Applying (b) first to $V_2$ and then to $V_1$, and using \lemm{nbhd}(b), we obtain
\begin{equation}
 \supp\bigl(V_1(V_2OV_2^\dagger)V_1^\dagger\bigr)
 \subseteq N_{s_1}(N_{s_2}(\supp O))
 \subseteq N_{s_1+s_2}(\supp O).
\end{equation}
Similarly, we obtain $\supp\bigl(V_2^\dagger(V_1^\dagger OV_1)V_2\bigr)\subseteq N_{s_1+s_2}(\supp O)$.
The product $V_1V_2$ therefore has spread at most $s_1+s_2$.

(d) We write
\begin{equation}
 O=O_S\otimes I_{S^c},\qquad
 P=P_S\otimes P_{S^c},
\end{equation}
where $S^c$ is the complement of $S$, and $P_S$ and $P_{S^c}$ are the products of the single-site unitaries $P_p$ over $p\in S$ and $p\in S^c$.
We obtain
\begin{equation}
 POP^\dagger=P_SO_SP_S^\dagger\otimes I_{S^c},\qquad
 P^\dagger OP=P_S^\dagger O_SP_S\otimes I_{S^c}.
\end{equation}
Both operators are therefore supported on $S$.
With $S=\supp O$, this shows that $P$ has spread $0$.
\end{proof}

\subsection{Proof of Proposition~\ref*{prop:main}}

\begin{proof}
We prove by induction on $j$ that $U_j$ is supported on $S_j$ and has spread at most $2^js$.
Both assertions hold for $j=0$ since $U_0=U$ and $S_0$ is the set of all sites.
Suppose that they hold for $j-1$.
We use the two expressions
\begin{equation}
 U_j=U_{j-1}(P_jU_{j-1}^\dagger P_j^\dagger)
     =(U_{j-1}P_jU_{j-1}^\dagger)P_j^\dagger.
\end{equation}

In the first expression, $U_{j-1}$ is supported on $S_{j-1}$ by the induction hypothesis, and so is $U_{j-1}^\dagger$ by \lemm{supp}(b).
The operator $P_jU_{j-1}^\dagger P_j^\dagger$ is then supported on $S_{j-1}$ by \lemm{spread}(d), since $P_j$ is transversal.
By \lemm{supp}(b), the product satisfies
\begin{equation}
 \supp U_j\subseteq S_{j-1}.
\end{equation}
On the other hand, in the second expression, $U_{j-1}P_jU_{j-1}^\dagger$ is supported on $N_{2^{j-1}s}(\supp P_j)$ by \lemm{spread}(b).
The definition of the neighborhood and \lemm{nbhd}(a) give
\begin{equation}
 \supp P_j=N_0(\supp P_j)\subseteq N_{2^{j-1}s}(\supp P_j),
\end{equation}
and $P_j^\dagger$ is therefore supported on $N_{2^{j-1}s}(\supp P_j)$ by \lemm{supp}(a) and (b).
By \lemm{supp}(b), the product satisfies
\begin{equation}
 \supp U_j\subseteq N_{2^{j-1}s}(\supp P_j).
\end{equation}
By \lemm{supp}(d), these two inclusions give
\begin{equation}
 \supp U_j\subseteq S_{j-1}\cap N_{2^{j-1}s}(\supp P_j)=S_j.
\end{equation}

In addition, by \lemm{spread}, the unitaries $U_{j-1}$, $P_j$, $U_{j-1}^\dagger$, and $P_j^\dagger$ have spreads at most $2^{j-1}s$, $0$, $2^{j-1}s$, and $0$, and their product $U_j$ has spread at most $2\cdot2^{j-1}s=2^js$.
This completes the induction, and the case $j=m$ gives $\supp U_m\subseteq S_m$.
\end{proof}

\subsection{Proof of Corollary~\ref*{corr:scalar}}

\begin{proof}
Let $V$ and $W$ be code-preserving unitaries.
The unitaries $VW$ and $V^\dagger$ commute with $JJ^\dagger$ and are therefore code-preserving.
Since $V$ commutes with $JJ^\dagger$ and $J^\dagger J=I$, we have
\begin{equation}
 VJ=VJJ^\dagger J=JJ^\dagger VJ=J\overline V.
\end{equation}
Applying this relation to $W$ and then to $V$ gives $VWJ=VJ\overline W=J\overline V\,\overline W$.
Multiplying by $J^\dagger$ from the left and using the definition $\overline V=J^\dagger VJ$, we obtain
\begin{equation}
 \overline{VW}=\overline V\,\overline W,\qquad
 \overline{V^\dagger}=\overline V^\dagger.
\end{equation}
These relations for $VV^\dagger=V^\dagger V=I$ show that $\overline V$ is unitary.

Each $U_j$ is a product of $U_{j-1}$, $P_j$, and their Hermitian conjugates, and it is therefore code-preserving by induction on $j$.
The relations above give
\begin{equation}
 \overline{U_j}=\gc{\overline{U_{j-1}}}{\overline{P_j}}
 \qquad (1\le j\le m),
\end{equation}
and $\overline{U_m}$ is the $m$-fold group commutator of $\overline U$ with $\overline{P_1},\dots,\overline{P_m}$.

(a) By \prop{main}, $U_m$ is supported on $S_m$.
If $S_m$ is correctable, the logical action $\overline{U_m}=J^\dagger U_mJ$ is a scalar $cI$ by the definition of a correctable set, and $\abs{c}=1$ since $\overline{U_m}$ is unitary.

(b) By \prop{main} with $m-1$ in place of $m$, $U_{m-1}$ is supported on $S_{m-1}$.
If $S_{m-1}\cap\supp P_m=\emptyset$, then $U_{m-1}$ and $P_m$ have disjoint supports.
\lemm{supp}(c) then gives $U_m=\gc{U_{m-1}}{P_m}=I$, and thus $\overline{U_m}=I$.
\end{proof}

\subsection{Proof of Theorem~\ref*{thrm:level}}

\begin{proof}
We prove by induction on $m$ that a unitary $V$ on $\mH$ belongs to $\mC_m(\mR)$ exactly when the $m$-fold group commutator $\gc{\cdots\gc{\gc V{r_1}}{r_2}\cdots}{r_m}$ is a scalar for all $r_1,\dots,r_m\in\mR$.
For $m=0$, the statement is the definition of $\mC_0(\mR)$, since a unitary $V=cI$ satisfies $\abs{c}=1$.
For $m\ge1$, Definition~\ref{deff:hier} states that $V\in\mC_m(\mR)$ exactly when $\gc V{r_1}\in\mC_{m-1}(\mR)$ for all $r_1\in\mR$, and the induction hypothesis for $\gc V{r_1}$ gives the statement.

We now apply this statement to $\overline U$.
Let $r_1,\dots,r_m\in\mR$.
By hypothesis, they have transversal implementations $P_1,\dots,P_m$ for which the set
\begin{equation}
 S_m=\bigcap_{j=1}^m N_{2^{j-1}s}(\supp P_j)
\end{equation}
is correctable.
By \corr{scalar}, the $m$-fold group commutator
\begin{equation}
 \gc{\cdots\gc{\gc{\overline U}{r_1}}{r_2}\cdots}{r_m}=\overline{U_m}
\end{equation}
is a scalar.
Since this holds for all $r_1,\dots,r_m\in\mR$, we obtain $\overline U\in\mC_m(\mR)$.
\end{proof}

\subsection{Proof of Corollary~\ref*{corr:bk}}
\label{sec:bk-proof}

We consider a Pauli stabilizer code~\cite{Gottesman1997} on qubits on a $D$-dimensional lattice.
The code space is the common eigenspace with eigenvalue $1$ of the stabilizer group $\mathcal G$, and the generators of $\mathcal G$ have supports of diameter at most $\xi$.
Here the diameter of a nonempty set $S$ of sites and the distance between two nonempty sets $S$ and $T$ of sites are defined with the metric $d$ of the main text as
\begin{equation}
 \operatorname{diam}S\coloneqq\max_{p,q\in S}d(p,q),\qquad
 \operatorname{dist}(S,T)\coloneqq\min_{p\in S,\,q\in T}d(p,q).
\end{equation}
We assume that $d(p,q)$ is the distance on the lattice, so that a set of sites of diameter $r$ contains $O(r^D)$ sites.
The code distance, which we also denote by $d$, is the smallest number of sites in the support of a code-preserving Pauli operator whose logical action is not a scalar.

The correctable sets of this code have the following properties, which we use in the proof of \corr{bk}.

\begin{slem}[Correctable sets of a stabilizer code]
\label{lemm:stab}
Let $S$ and $T$ be sets of sites.
\begin{enumerate}[\upshape (a)]
\item The set $S$ is correctable if and only if every code-preserving Pauli operator supported on $S$ has a scalar logical action.
\item If $S$ consists of fewer than $d$ sites, then $S$ is correctable.
\item (Union lemma) If $S$ and $T$ are correctable and $\operatorname{dist}(S,T)>\xi$, then $S\cup T$ is correctable.
\end{enumerate}
\end{slem}

\begin{proof}
(a) A correctable set satisfies the condition by definition.
Conversely, suppose that every code-preserving Pauli operator supported on $S$ has a scalar logical action.
Every operator $O$ supported on $S$ is a linear combination $O=\sum_kc_kP_k$ of Pauli operators $P_k$ supported on $S$.
If $P_k$ is code-preserving, $J^\dagger P_kJ$ is a scalar by assumption.
If $P_k$ is not code-preserving, it anticommutes with an element of $\mathcal G$ and maps the code space to its orthogonal complement, so that $J^\dagger P_kJ=0$.
The operator $J^\dagger OJ=\sum_kc_kJ^\dagger P_kJ$ is therefore a scalar, and $S$ is correctable.

(b) This statement follows from (a) and the definition of the code distance.

(c) Let $P$ be a code-preserving Pauli operator supported on $S\cup T$.
The sets $S$ and $T$ do not intersect since $\operatorname{dist}(S,T)>\xi\ge0$, and $P$ therefore factorizes as
\begin{equation}
 P=P_SP_T
\end{equation}
with Pauli operators $P_S$ and $P_T$ supported on $S$ and $T$.

We show that $P_S$ and $P_T$ are code-preserving.
A Pauli operator is code-preserving if and only if it commutes with every generator of $\mathcal G$.
We first show that $P_S$ commutes with every generator $g$.
The support of $g$ has diameter at most $\xi$, whereas $\operatorname{dist}(S,T)>\xi$.
The support of $g$ therefore does not intersect at least one of the sets $S$ and $T$.
In the first case, $g$ commutes with $P_S$ by \lemm{supp}(c).
In the second case, $g$ commutes with $P_T$ by \lemm{supp}(c) and with the code-preserving operator $P$, and hence with
\begin{equation}
 P_S=PP_T^\dagger.
\end{equation}
The operator $P_S$ thus commutes with every generator of $\mathcal G$ and is code-preserving.
The same argument with $S$ and $T$ exchanged shows that $P_T$ is code-preserving.

Since $S$ and $T$ are correctable, the logical actions $\overline{P_S}$ and $\overline{P_T}$ are scalars by (a), and so is $\overline P=\overline{P_S}\,\overline{P_T}$.
Since $P$ is an arbitrary code-preserving Pauli operator supported on $S\cup T$, the set $S\cup T$ is correctable by (a).
\end{proof}

We also use the following two facts.
\begin{enumerate}
\item (Cleaning lemma~\cite{BravyiTerhal2009}) If a set $S$ of sites is correctable, every logical Pauli operator has a transversal implementation by a Pauli operator supported on the complement of $S$.
\item (Partition~\cite{BravyiKonig2013}) For a length $\ell$ that is large compared with the lattice spacing, the set of all sites is a disjoint union of sets $Y_1,\dots,Y_{D+1}$. Each $Y_j$ is a union of subsets of diameter $O(\ell)$, and the distance between any two of these subsets is $\Omega(\ell)$.
\end{enumerate}

\begin{proof}
Let $\mR$ be the group of logical Pauli operators.
In \corr{bk}, we assume that the lattice spacing, $\xi$, and $s$ are sufficiently small compared with $d^{1/D}$.
We measure lengths in units of the lattice spacing and can therefore choose a length $\ell$ with
\begin{equation}
 1,\ \xi,\ 2^{D-1}s\ll\ell\ll d^{1/D}.
\end{equation}
Let $Y_1,\dots,Y_{D+1}$ be the sets of the partition for this length, and let $Y_{j,1},Y_{j,2},\dots$ be the subsets of $Y_j$ in the partition, so that
\begin{equation}
 Y_j=\bigcup_kY_{j,k},\qquad
 \operatorname{diam}Y_{j,k}=O(\ell),\qquad
 \operatorname{dist}(Y_{j,k},Y_{j,k'})=\Omega(\ell)\quad(k\ne k').
\end{equation}

We first show that the neighborhood $N_\ve(Y_j)$ is correctable for $1\le j\le D+1$ and $0\le\ve\le2^{D-1}s$.
By the definition of the neighborhood, we have
\begin{equation}
 N_\ve(Y_j)=\bigcup_kN_\ve(Y_{j,k}).
\end{equation}
The triangle inequality gives
\begin{equation}
 \operatorname{diam}N_\ve(Y_{j,k})\le\operatorname{diam}Y_{j,k}+2\ve=O(\ell).
\end{equation}
Since a set of sites of diameter $O(\ell)$ contains $O(\ell^D)$ sites and $\ell\ll d^{1/D}$, the set $N_\ve(Y_{j,k})$ contains fewer than $d$ sites.
It is therefore correctable by \lemm{stab}(b).

For $1\le j\le D+1$ and $0\le\ve\le2^{D-1}s$, the triangle inequality also gives
\begin{equation}
 \operatorname{dist}\bigl(N_\ve(Y_{j,k}),N_\ve(Y_{j,k'})\bigr)\ge\operatorname{dist}(Y_{j,k},Y_{j,k'})-2\ve=\Omega(\ell)\quad(k\ne k'),
\end{equation}
which is greater than $\xi$.
Adding the sets $N_\ve(Y_{j,k})$ one at a time and using \lemm{stab}(c) at each step, we find that their union $N_\ve(Y_j)$ is correctable.

We now define
\begin{equation}
 \Omega_j\coloneqq Y_j^c\qquad(1\le j\le D),
\end{equation}
where $Y_j^c$ is the complement of $Y_j$, and show that $\Omega_1,\dots,\Omega_D$ form a cleaning sequence of length $D$ and spread $s$ for $\mR$.
For condition (a) of Definition~\ref{deff:cleanable}, the set of all sites is the disjoint union of $Y_1,\dots,Y_{D+1}$, and we thus have
\begin{equation}
 \Omega_1\cap\dots\cap\Omega_D=(Y_1\cup\dots\cup Y_D)^c=Y_{D+1}=N_0(Y_{D+1}).
\end{equation}
This set is correctable by the statement above with $\ve=0$.

For condition (b), let $1\le j\le D$ and $r\in\mR$.
The neighborhood $N_{2^{j-1}s}(Y_j)$ is correctable by the statement above with $\ve=2^{j-1}s$.
By the cleaning lemma, the logical Pauli operator $r$ has a transversal implementation $P_r$ supported on the complement of this neighborhood, so that
\begin{equation}
 \supp P_r\cap N_{2^{j-1}s}(Y_j)=\emptyset.
\end{equation}
Since the metric $d$ is symmetric, this relation is equivalent to
\begin{equation}
 N_{2^{j-1}s}(\supp P_r)\cap Y_j=\emptyset,
\end{equation}
and we obtain
\begin{equation}
 N_{2^{j-1}s}(\supp P_r)\subseteq Y_j^c=\Omega_j.
\end{equation}

The sets $\Omega_1,\dots,\Omega_D$ thus form a cleaning sequence, and \corr{partition} gives $\overline U\in\mC_D(\mR)$.
For the group $\mR$ of logical Pauli operators, the set $\mC_D(\mR)$ is the $D$th level of the Clifford hierarchy.
\end{proof}

\section{Quantum double models on the \texorpdfstring{$D$}{D}-dimensional torus}
\label{sec:gauge}

In this section, we consider the quantum double model of a finite group $G$ on the $D$-dimensional torus with $D\ge2$, where $G$ may be non-Abelian.
This model generalizes the two-dimensional quantum double model~\cite{Kitaev2003} to $D$ dimensions, and for $G=\mbZ_2$ it is the $D$-dimensional toric code~\cite{Dennis2002}.
We apply \corr{partition} to this code and derive the statements of the main text.
We first define the code and its transversal logical operators.
We then show that unions of separated boxes are correctable and construct a cleaning sequence of length $D$.
We finally apply the resulting bound to diagonal logical gates.

\subsection{Definition of the code}
\label{sec:gauge-code}

We first define the lattice and the physical Hilbert space, and then the plaquette operators and the vertex operators, which determine the code space.

\begin{sdefinition}[Lattice]
\label{deff:gauge-lattice}
Let $D\ge2$ and $L\ge4$.
The vertices of the lattice are the points $v=(v_1,\dots,v_D)$ of the torus $\Lambda\coloneqq(\mbZ_L)^D$.
The distance between two vertices is
\begin{equation}
 d(v,v')\coloneqq\max_{1\le i\le D}\abs{v_i-v_i'}_L,
\end{equation}
where $\abs{x}_L\coloneqq\min(x,L-x)$ for $x\in\{0,\dots,L-1\}$ is the cyclic distance of $x\in\mbZ_L$ from zero.

For each vertex $v$ and each direction $1\le i\le D$, an edge $e_{v,i}$ connects the adjacent vertices $v$ and $v+\hat\imath$, where $\hat\imath$ is the unit vector in direction $i$.
We orient this edge from $v$ to $v+\hat\imath$.
We write $E$ for the set of all edges.

For each vertex $v$ and each pair of directions $i\ne j$, a plaquette $p_{v,ij}$ is the square with the vertices $v$, $v+\hat\imath$, $v+\hat\jmath$, and $v+\hat\imath+\hat\jmath$.
\end{sdefinition}

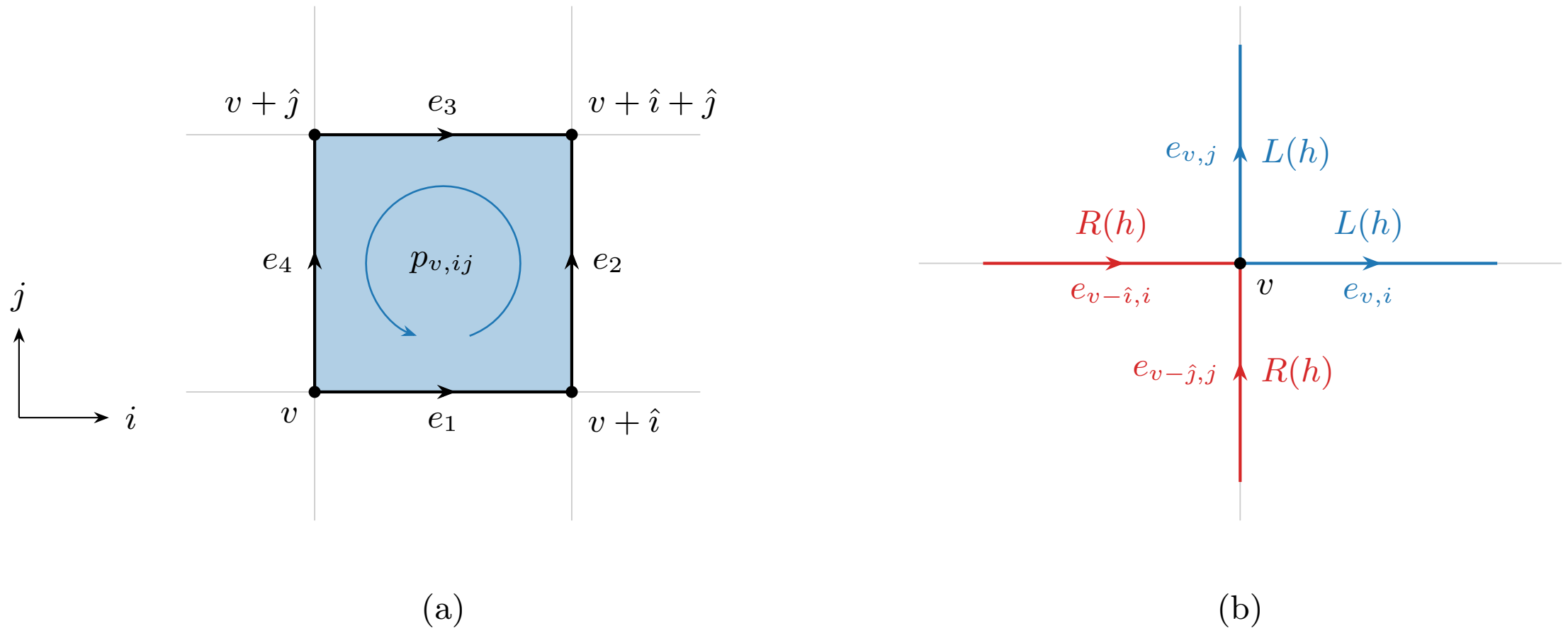
\begin{figure}[t]
\centering
\begin{tikzpicture}[x=2.4cm,y=2.4cm,
  every node/.style={font=\small},
  edge/.style={line width=0.8pt,postaction={decorate},
    decoration={markings,mark=at position 0.55 with {\arrow{Stealth[length=5pt]}}}}]
  \foreach \x in {0,1}{
    \draw[lattice grid] (\x,-0.5) -- (\x,1.5);
    \draw[lattice grid] (-0.5,\x) -- (1.5,\x);}
  \path[solid strip] (0,0) rectangle (1,1);
  \node at (0.5,0.5) {$p_{v,ij}$};
  \draw[-{Stealth[length=4pt]},MplBlue,line width=0.5pt] (0.5,0.5) ++(-70:0.3) arc (-70:250:0.3);
  \draw[edge] (0,0) -- (1,0) node[midway,below=2pt] {$e_1$};
  \draw[edge] (0,1) -- (1,1) node[midway,above=2pt] {$e_3$};
  \draw[edge] (0,0) -- (0,1) node[midway,left=2pt] {$e_4$};
  \draw[edge] (1,0) -- (1,1) node[midway,right=2pt] {$e_2$};
  \foreach \p in {(0,0),(1,0),(0,1),(1,1)}{\fill \p circle (1.6pt);}
  \node[below left=1pt] at (0,0) {$v$};
  \node[below right=1pt] at (1,0) {$v+\hat\imath$};
  \node[above left=1pt] at (0,1) {$v+\hat\jmath$};
  \node[above right=1pt] at (1,1) {$v+\hat\imath+\hat\jmath$};
  \node at (0.5,-0.85) {(a)};
  \begin{scope}[shift={(3.6,0.5)}]
    \draw[lattice grid] (-1.25,0) -- (1.25,0);
    \draw[lattice grid] (0,-1.0) -- (0,1.0);
    \draw[edge,MplBlue] (0,0) -- (1,0) node[midway,below=2pt] {$e_{v,i}$} node[midway,above=2pt] {$L(h)$};
    \draw[edge,MplBlue] (0,0) -- (0,0.85) node[midway,left=2pt] {$e_{v,j}$} node[midway,right=2pt] {$L(h)$};
    \draw[edge,MplRed] (-1,0) -- (0,0) node[midway,below=2pt] {$e_{v-\hat\imath,i}$} node[midway,above=2pt] {$R(h)$};
    \draw[edge,MplRed] (0,-0.85) -- (0,0) node[midway,left=2pt] {$e_{v-\hat\jmath,j}$} node[midway,right=2pt] {$R(h)$};
    \fill (0,0) circle (1.6pt);
    \node[below right=1pt] at (0,0) {$v$};
    \node at (0,-1.35) {(b)};
  \end{scope}
  \draw[-{Stealth[length=4pt]},line width=0.4pt] (-1.15,-0.1) -- (-0.8,-0.1) node[right=1pt] {$i$};
  \draw[-{Stealth[length=4pt]},line width=0.4pt] (-1.15,-0.1) -- (-1.15,0.25) node[above=1pt] {$j$};
\end{tikzpicture}
\caption{(a) Plaquette $p_{v,ij}$ of the lattice with its four vertices and its four boundary edges. The arrows on the edges show their orientations, and the circular arrow shows the path of the product in \cref{eq:gauge-plaq}. (b) Action of $A_v(h)$ in \cref{eq:gauge-vertex} on the edges that contain the vertex $v$, shown for the two directions $i$ and $j$.}
\label{fig:plaquette}
\end{figure}

We next place the degrees of freedom on the edges of this lattice to define the physical Hilbert space.
Each edge carries a basis state for every element of $G$.

\begin{sdefinition}[Physical Hilbert space]
\label{deff:gauge-hilbert}
Each edge $e\in E$ carries the Hilbert space $\mH^{(e)}\coloneqq\mbC[G]$ with the orthonormal basis $\{\ket{g}\mid g\in G\}$. The physical Hilbert space is
\begin{equation}
 \mH_{\rm p}\coloneqq\bigotimes_{e\in E}\mH^{(e)}.
\end{equation}
A \emph{configuration} is an element $\mathbf g=(g_e)_{e\in E}$ of $G^{\abs{E}}$.
The physical Hilbert space is spanned by the orthonormal basis vectors
\begin{equation}
 \ket{\mathbf g}\coloneqq\bigotimes_{e\in E}\ket{g_e}\qquad(\mathbf g\in G^{\abs{E}}).
\end{equation}
\end{sdefinition}

In the setup of the main text, we take the vertices as the sites.
The site $v$ contains the $D$ edges $e_{v,1},\dots,e_{v,D}$.

The code space is the common eigenspace with eigenvalue $1$ of the plaquette operators and the vertex operators.
We first define the plaquette operators as follows.

\begin{sdefinition}[Plaquette operators]
\label{deff:gauge-flat}
Let $p=p_{v,ij}$ be a plaquette.
Starting at $v$ and going counterclockwise in Fig.~\ref{fig:plaquette}(a), we encounter the edges
\begin{equation}
 e_1=e_{v,i},\qquad e_2=e_{v+\hat\imath,j},\qquad e_3=e_{v+\hat\jmath,i},\qquad e_4=e_{v,j}.
\end{equation}
The product of a configuration $\mathbf g$ around $p$ is
\begin{equation}
 g_{\partial p}\coloneqq g_{e_1}g_{e_2}g_{e_3}^{-1}g_{e_4}^{-1}.
 \label{eq:gauge-plaq}
\end{equation}
The path traverses $e_1$ and $e_2$ along their orientations and $e_3$ and $e_4$ against them, hence the two inverses.
The \emph{plaquette operator} $B_p$ is the orthogonal projector
\begin{equation}
 B_p\ket{\mathbf g}\coloneqq\delta_{g_{\partial p},1}\ket{\mathbf g}.
\end{equation}
\end{sdefinition}

A configuration satisfies the \emph{plaquette condition} at $p$ if $g_{\partial p}=1$, and it is \emph{flat} if it satisfies the plaquette condition at every plaquette.
Exchanging $i$ and $j$ replaces $g_{\partial p}$ by its inverse, so that the operator $B_p$ and the plaquette condition depend only on the plaquette $p$.

We next define the vertex operators as follows.

\begin{sdefinition}[Vertex operators]
\label{deff:gauge-vertex}
For an edge $e$ and an element $h\in G$, the left and right multiplications are the unitaries on $\mH^{(e)}$ defined by
\begin{equation}
 L_e(h)\ket{g}\coloneqq\ket{hg},\qquad
 R_e(h)\ket{g}\coloneqq\ket{gh^{-1}}.
\end{equation}
For a vertex $v$ and an element $h\in G$, we define the unitary [Fig.~\ref{fig:plaquette}(b)]
\begin{equation}
 A_v(h)\coloneqq\prod_{i=1}^DL_{e_{v,i}}(h)\,R_{e_{v-\hat\imath,i}}(h).
 \label{eq:gauge-vertex}
\end{equation}
The \emph{vertex operator} $A_v$ is the orthogonal projector
\begin{equation}
 A_v\coloneqq\frac{1}{\abs{G}}\sum_{h\in G}A_v(h).
\end{equation}
\end{sdefinition}

The operators $A_v(h)$ at different vertices commute.
A \emph{gauge transformation} is the product
\begin{equation}
 A_{\mathbf h}\coloneqq\prod_{v\in\Lambda}A_v(h_v)
\end{equation}
for an element $\mathbf h=(h_v)_{v\in\Lambda}$ of $G^{\abs{\Lambda}}$.
It acts as
\begin{equation}
 A_{\mathbf h}\ket{\mathbf g}=\ket{\mathbf h\cdot\mathbf g},\qquad
 (\mathbf h\cdot\mathbf g)_{e_{v,i}}\coloneqq h_v\,g_{e_{v,i}}\,h_{v+\hat\imath}^{-1}.
\end{equation}
Gauge transformations map flat configurations to flat configurations.

For $G=\mbZ_2$, the operators $B_p$ and $A_v$ are the plaquette and star projectors of the toric code,
\begin{equation}
 B_p=\frac12\Bigl(1+\prod_{e\in\partial p}Z_e\Bigr),\qquad
 A_v=\frac12\Bigl(1+\prod_{e\ni v}X_e\Bigr),
\end{equation}
where $Z_e$ and $X_e$ are the Pauli operators on the edge $e$.
The first product is over the four boundary edges of $p$, and the second is over the $2D$ edges that contain $v$.

We now define the code space as the common eigenspace with eigenvalue $1$ of all plaquette operators and all vertex operators.

\begin{sdefinition}[Code space]
\label{deff:gauge-code}
The code space is the subspace
\begin{equation}
 \mH_{\rm c}\coloneqq\bigl\{\ket{\psi}\in\mH_{\rm p}\bigm| B_p\ket{\psi}=A_v\ket{\psi}=\ket{\psi}\ \text{for all plaquettes $p$ and all vertices $v$}\bigr\}.
 \label{eq:gauge-codespace}
\end{equation}
\end{sdefinition}

We next give an orthonormal basis of the code space.
Two flat configurations $\mathbf g$ and $\mathbf g'$ are gauge equivalent, written $\mathbf g\sim\mathbf g'$, if $\mathbf g'=\mathbf h\cdot\mathbf g$ for some $\mathbf h\in G^{\abs{\Lambda}}$.
The set of equivalence classes is
\begin{equation}
 \mM\coloneqq\bigl\{\mathbf g\in G^{\abs{E}}\bigm|\text{$\mathbf g$ is flat}\bigr\}/{\sim},
\end{equation}
and we call its elements \emph{gauge orbits}.
We write $[\mathbf g]$ for the gauge orbit of a flat configuration $\mathbf g$.

\begin{slem}[Basis of the code space]
\label{lemm:gauge-basis}
The uniform superpositions of the configurations in a gauge orbit,
\begin{equation}
 \abs{[\mathbf g]}^{-1/2}\sum_{\mathbf g'\in[\mathbf g]}\ket{\mathbf g'}\qquad([\mathbf g]\in\mM),
 \label{eq:gauge-basis}
\end{equation}
form an orthonormal basis of the code space $\mH_{\rm c}$.
\end{slem}
\begin{proof}
The condition $B_p\ket{\psi}=\ket{\psi}$ for all plaquettes $p$ selects the superpositions of flat configurations.
Since $A_v$ is the average of the unitaries $A_v(h)$ over the group $G$, the condition $A_v\ket{\psi}=\ket{\psi}$ for all vertices $v$ is equivalent to the invariance of $\ket{\psi}$ under all $A_v(h)$, and hence under all gauge transformations.
Gauge transformations permute configurations, so invariance is equivalent to constant amplitudes on each orbit. Since distinct orbits are disjoint, their normalized uniform superpositions form an orthonormal basis.
\end{proof}

We take the logical Hilbert space to be $\mH\coloneqq\mbC[\mM]$ and define the encoding $J$ by mapping each basis state $\ket{[\mathbf g]}$ to the corresponding state in \cref{eq:gauge-basis}.

\subsection{Transversal logical operators}

We now define the transversal logical operators of the code, which generalize the logical Pauli operators of the toric code.
Their labels are the elements of the center of $G$ and the one-dimensional characters of $G$, which we define first.

\begin{sdefinition}[Center and one-dimensional characters]
\label{deff:gauge-center}
The \emph{center} of $G$ is the subgroup of the elements that commute with all elements of $G$,
\begin{equation}
 Z(G)\coloneqq\{c\in G\mid cg=gc\ \text{for all $g\in G$}\}.
\end{equation}
A \emph{one-dimensional character} of $G$ is a map $\chi\colon G\to\mathrm U(1)$ that preserves the product, and these maps form the group
\begin{equation}
 \widehat G\coloneqq\operatorname{Hom}(G,\mathrm U(1))=\{\chi\colon G\to\mathrm U(1)\mid\chi(gh)=\chi(g)\chi(h)\ \text{for all $g,h\in G$}\}.
\end{equation}
\end{sdefinition}

We next define the two families of operators.
A membrane multiplies the components on the edges of direction $i$ that start on a hyperplane by an element of the center of $G$.
A string is the product of diagonal operators on the edges along a straight line, whose eigenvalues are the values of a one-dimensional character of $G$.

\begin{sdefinition}[Membranes and strings]
\label{deff:gauge-operators}
For a direction $1\le i\le D$, an element $t\in\mbZ_L$, and a vertex $u\in\Lambda$, the \emph{membrane} of $c\in Z(G)$ and the \emph{string} of $\chi\in\widehat G$ are the unitaries
\begin{equation}
 M_i^c(t)\coloneqq\prod_{v:\,v_i=t}L_{e_{v,i}}(c),\qquad
 W_i^\chi(u)\coloneqq\sum_{\mathbf g\in G^{\abs{E}}}\,\prod_{x\in\mbZ_L}\chi\bigl(g_{e_{u+x\hat\imath,i}}\bigr)\ketbra{\mathbf g}{\mathbf g}.
 \label{eq:gauge-membrane}
\end{equation}
The first product is over the vertices of the hyperplane $v_i=t$, and the second is over the vertices of the line through $u$ in direction $i$.
The string is diagonal in the basis $\ket{\mathbf g}$, and it is the product of the diagonal unitaries with the eigenvalues $\chi(g_e)$ on the edges $e$ of this line.
\end{sdefinition}

\begin{figure}[t]
\centering
\begin{tikzpicture}[x=0.8cm,y=0.8cm,
  every node/.style={font=\small},
  act/.style={line width=1.6pt,postaction={decorate},
    decoration={markings,mark=at position 0.62 with {\arrow{Stealth[length=4.5pt]}}}}]
  \begin{scope}
    \foreach \x in {0,...,5}{\draw[lattice grid] (\x,-0.4) -- (\x,4.4);}
    \foreach \y in {0,...,4}{\draw[lattice grid] (-0.4,\y) -- (5.4,\y);}
    \foreach \y in {0,...,4}{
      \draw[act,MplBlue] (2,\y) -- (3,\y);
      \fill (2,\y) circle (1.8pt);}
    \node[above] at (2,4.4) {$v_i=t$};
    \node[right] at (5.5,2) {$M_i^c(t)$};
    \node at (2.5,-1.0) {(a)};
  \end{scope}
  \begin{scope}[shift={(10.5,0)}]
    \foreach \x in {0,...,5}{\draw[lattice grid] (\x,-0.4) -- (\x,4.4);}
    \foreach \y in {0,...,4}{\draw[lattice grid] (-0.4,\y) -- (5.4,\y);}
    \foreach \x in {0,...,4}{
      \draw[act,MplRed] (\x,2) -- (\x+1,2);}
    \foreach \x in {0,...,5}{\fill (\x,2) circle (1.8pt);}
    \node[below left=0pt] at (1,2) {$u$};
    \node[right] at (5.5,2) {$W_i^\chi(u)$};
    \node at (2.5,-1.0) {(b)};
  \end{scope}
  \draw[-{Stealth[length=4pt]},line width=0.4pt] (-2.6,0.2) -- (-1.5,0.2) node[right=1pt] {$i$};
  \draw[-{Stealth[length=4pt]},line width=0.4pt] (-2.6,0.2) -- (-2.6,1.3) node[above=1pt] {$j$};
\end{tikzpicture}
\caption{Transversal logical operators for $D=2$. (a) The membrane $M_i^c(t)$ acts on the edges of direction $i$ (thick lines) that start at the vertices of the hyperplane $v_i=t$ (dots). (b) The string $W_i^\chi(u)$ acts on the edges of direction $i$ along the line through $u$ in direction $i$.}
\label{fig:membrane-string}
\end{figure}
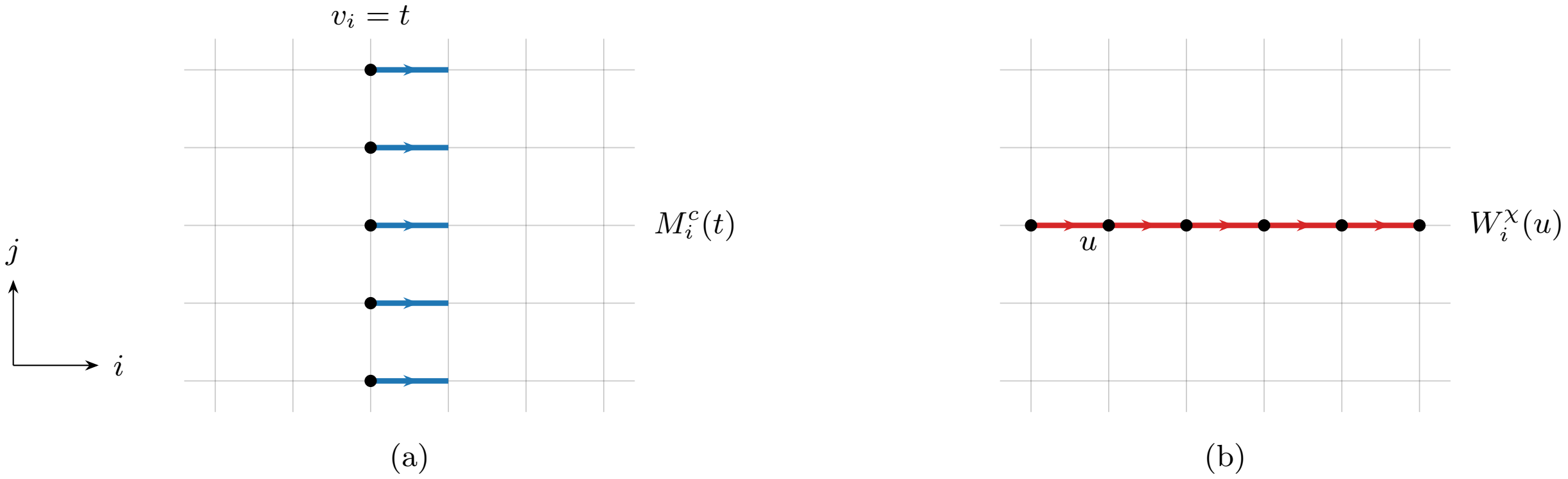

Both operators are products of unitaries on single edges, and they are therefore transversal (Fig.~\ref{fig:membrane-string}).
Each of these edges $e_{v,i}$ belongs to the site $v$ at which it starts, so that the supports for $c\neq1$ and $\chi\neq1$ are
\begin{equation}
 \supp M_i^c(t)=\{v\in\Lambda\mid v_i=t\},\qquad
 \supp W_i^\chi(u)=\{u+x\hat\imath\in\Lambda\mid x\in\mbZ_L\}.
 \label{eq:gauge-supports}
\end{equation}
The support of the membrane is the hyperplane $v_i=t$, and the support of the string is the line through $u$ in direction $i$.
For $c=1$ and $\chi=1$, the two operators are the identity.
Their actions on the code space are independent of the positions $t$ and $u$, as we show in \lemm{movable}(b).

In the language of gauge theory, the string is a Wilson line~\cite{Wilson1974} of the one-dimensional character $\chi$, and the membrane is a Gukov--Witten operator~\cite{GukovWitten2006,RudeliusShao2020} of the central element $c$.
For $D=2$, they transport the Abelian anyons of the quantum double model~\cite{Kitaev2003} around a cycle of the torus, a charge for the string and a flux for the membrane.

For $G=\mbZ_2$, the membrane and the string of the nontrivial elements $c$ and $\chi$ are the products of the Pauli operators $X_e$ and $Z_e$ over these edges, which are logical Pauli operators of the toric code.

We next prove these properties of the membranes and the strings.

\begin{slem}[Action of membranes and strings]
\label{lemm:movable}
The membranes $M_i^c(t)$ and the strings $W_i^\chi(u)$ have the following properties.
\begin{enumerate}[\upshape (a)]
\item They are code-preserving.
\item Their logical actions, which we denote by $\mu_i^c$ and $\omega_i^\chi$, are independent of $t$ and $u$, respectively.
\item The operators $\mu_i^c$ permute the basis states $\ket{[\mathbf g]}$, commute with each other, and satisfy $\mu_i^c\mu_i^{c'}=\mu_i^{cc'}$.
\end{enumerate}
\end{slem}
\begin{proof}
(a) We first consider the membrane.
Since $c$ is central, the left multiplication by $c$ commutes with both multiplications by $h\in G$ on the same edge,
\begin{equation}
 L_e(c)L_e(h)\ket{g}=\ket{chg}=\ket{hcg}=L_e(h)L_e(c)\ket{g},\qquad
 L_e(c)R_e(h)\ket{g}=\ket{cgh^{-1}}=R_e(h)L_e(c)\ket{g}.
\end{equation}
The membrane therefore commutes with all $A_v(h)$ and all $A_v$.
It maps $\ket{\mathbf g}$ to $\ket{\mathbf g'}$ with $g'_{e_{v,i}}=cg_{e_{v,i}}$ for $v_i=t$ and $g'_e=g_e$ on the other edges.
For a plaquette $p=p_{v,ij}$ with $v_i=t$, the edges $e_1$ and $e_3$ in Fig.~\ref{fig:plaquette}(a) receive the factor $c$, and we obtain
\begin{equation}
 g'_{\partial p}=(cg_{e_1})g_{e_2}(cg_{e_3})^{-1}g_{e_4}^{-1}=g_{\partial p}.
\end{equation}
The other plaquettes contain only edges with $g'_e=g_e$.
The membrane therefore commutes with all $B_p$, and it is code-preserving.

We next consider the string.
By \cref{eq:gauge-membrane}, the eigenvalue of the string on a basis state is the product of the values of $\chi$ on the components along the line.
Since $\chi$ preserves the product, this eigenvalue is the value of $\chi$ on the product of the components,
\begin{equation}
 W_i^\chi(u)\ket{\mathbf g}
 =\prod_{x\in\mbZ_L}\chi\bigl(g_{e_{u+x\hat\imath,i}}\bigr)\ket{\mathbf g}
 =\chi\bigl(g_{e_{u,i}}\,g_{e_{u+\hat\imath,i}}\cdots g_{e_{u+(L-1)\hat\imath,i}}\bigr)\ket{\mathbf g}.
\end{equation}
The string is diagonal and commutes with all $B_p$.
A gauge transformation replaces $g_{e_{v,i}}$ by $h_vg_{e_{v,i}}h_{v+\hat\imath}^{-1}$, and the factors at the intermediate vertices of the line cancel,
\begin{equation}
 \prod_{x=0}^{L-1}\bigl(h_{u+x\hat\imath}\,g_{e_{u+x\hat\imath,i}}\,h_{u+(x+1)\hat\imath}^{-1}\bigr)
 =h_u\bigl(g_{e_{u,i}}\,g_{e_{u+\hat\imath,i}}\cdots g_{e_{u+(L-1)\hat\imath,i}}\bigr)h_u^{-1},
\end{equation}
where the product is ordered with increasing $x$ from left to right.
Since $\chi(hgh^{-1})=\chi(g)$, the eigenvalue is unchanged.
The string therefore commutes with all gauge transformations, in particular with all $A_v(h)$ and all $A_v$, and it is code-preserving.

(b) We first consider the membrane.
Let $\mathbf h$ be the gauge transformation with $h_v=c$ for $v_i=t+1$ and $h_v=1$ otherwise.
Since $c$ is central, it acts on the components as
\begin{equation}
 (\mathbf h\cdot\mathbf g)_{e_{v,k}}=h_v\,g_{e_{v,k}}\,h_{v+\hat k}^{-1}=
 \begin{cases}
  c\,g_{e_{v,k}} & (k=i,\ v_i=t+1),\\
  c^{-1}g_{e_{v,k}} & (k=i,\ v_i=t),\\
  g_{e_{v,k}} & (\text{otherwise}),
 \end{cases}
\end{equation}
where $\hat k$ is the unit vector in direction $k$.
This is the action of $M_i^c(t+1)M_i^c(t)^\dagger$, and we obtain
\begin{equation}
 M_i^c(t+1)=A_{\mathbf h}M_i^c(t).
\end{equation}
Gauge transformations act as the identity on the code space, and the membrane is code-preserving by (a).
Every state $\ket{\psi}$ of the code space therefore satisfies $M_i^c(t+1)\ket{\psi}=M_i^c(t)\ket{\psi}$, and the logical action is independent of $t$.

We next consider the string.
The vertices $u$ and $u+\hat\imath$ lie on the same line, and therefore $W_i^\chi(u+\hat\imath)=W_i^\chi(u)$.
For a direction $j\ne i$, applying $\chi$ to the plaquette condition $g_{\partial p}=1$ at $p=p_{v,ij}$ gives
\begin{equation}
 \chi\bigl(g_{e_{v,i}}\bigr)=\chi\bigl(g_{e_{v+\hat\jmath,i}}\bigr)\,\frac{\chi\bigl(g_{e_{v,j}}\bigr)}{\chi\bigl(g_{e_{v+\hat\imath,j}}\bigr)}.
\end{equation}
We take the product of this relation over the vertices $v=u+x\hat\imath$ of the line through $u$,
\begin{equation}
 \prod_{x\in\mbZ_L}\chi\bigl(g_{e_{u+x\hat\imath,i}}\bigr)
 =\prod_{x\in\mbZ_L}\chi\bigl(g_{e_{u+\hat\jmath+x\hat\imath,i}}\bigr)\,
 \prod_{x\in\mbZ_L}\frac{\chi\bigl(g_{e_{u+x\hat\imath,j}}\bigr)}{\chi\bigl(g_{e_{u+(x+1)\hat\imath,j}}\bigr)}
 =\prod_{x\in\mbZ_L}\chi\bigl(g_{e_{u+\hat\jmath+x\hat\imath,i}}\bigr).
\end{equation}
The last product of ratios equals $1$, because its numerators and denominators run over the same edges of direction $j$.
The two sides are the eigenvalues of $W_i^\chi(u)$ and $W_i^\chi(u+\hat\jmath)$, and we obtain $W_i^\chi(u)\ket{\mathbf g}=W_i^\chi(u+\hat\jmath)\ket{\mathbf g}$ for every flat configuration $\mathbf g$.
The states of the code space are superpositions of flat configurations, and the logical action is therefore independent of $u$.

(c) As in (a), we write $M_i^c(t)\ket{\mathbf g}=\ket{\mathbf g'}$.
By (a), the configuration $\mathbf g'$ is flat if $\mathbf g$ is flat, and the membrane commutes with all gauge transformations,
\begin{equation}
 M_i^c(t)\ket{\mathbf h\cdot\mathbf g}=A_{\mathbf h}M_i^c(t)\ket{\mathbf g}=\ket{\mathbf h\cdot\mathbf g'}.
\end{equation}
The membrane therefore maps the gauge orbit $[\mathbf g]$ bijectively onto the gauge orbit $[\mathbf g']$.
The two orbits have the same size, and we obtain
\begin{equation}
 M_i^c(t)J\ket{[\mathbf g]}=\abs{[\mathbf g]}^{-1/2}\sum_{\mathbf g''\in[\mathbf g']}\ket{\mathbf g''}=J\ket{[\mathbf g']}.
\end{equation}
The logical action is $\mu_i^c\ket{[\mathbf g]}=\ket{[\mathbf g']}$, which is a permutation of the basis states.
For the remaining two statements, we use the relations
\begin{equation}
 L_e(c)L_e(c')=L_e(cc')=L_e(c')L_e(c)\qquad(c,c'\in Z(G)).
\end{equation}
They give $M_i^c(t)M_i^{c'}(t)=M_i^{cc'}(t)$, and all membranes commute with each other.
The logical actions inherit both properties.
\end{proof}

Throughout this section, we take the group generated by these logical actions as the reference group of the relative Clifford hierarchy,
\begin{equation}
 \mR_G\coloneqq\bigl\langle\mu_i^c,\ \omega_i^\chi\bigm|1\le i\le D,\ c\in Z(G),\ \chi\in\widehat G\bigr\rangle.
 \label{eq:gauge-RG}
\end{equation}
For $G=\mbZ_2$, the operators $\mu_i^c$ and $\omega_i^\chi$ of the nontrivial elements $c$ and $\chi$ are the logical Pauli operators $X_i$ and $Z_i$ of the toric code~\cite{Dennis2002}, and $\mR_G$ is the Pauli group on $D$ logical qubits up to phases.

\subsection{Correctable unions of boxes}
\label{sec:app-gauge}

We next identify the correctable sets that we use in the proof of \thrm{gauge}.
They are unions of boxes that are separated from each other.
We first define the boxes.

\begin{sdefinition}[Boxes]
\label{deff:gauge-box}
The \emph{box} with corner $v_0\in\Lambda$ and side lengths $\ell=(\ell_1,\dots,\ell_D)$, where $1\le\ell_i\le L-1$, is defined as the set of vertices
\begin{equation}
 Q(v_0,\ell)\coloneqq\{v_0+x\mid x\in\mbZ^D,\ 0\le x_i\le\ell_i-1\ \text{for all $i$}\}.
 \label{eq:gauge-box}
\end{equation}
The \emph{interior edges} of the box are defined as the edges with both endpoints in it,
\begin{equation}
 E(v_0,\ell)\coloneqq\{e_{v,i}\mid v\in Q(v_0,\ell),\ v+\hat\imath\in Q(v_0,\ell)\}.
\end{equation}
If all side lengths satisfy $\ell_i\le L-3$, the \emph{extended box} is defined by adding one layer of vertices on each side of the box,
\begin{equation}
 \widetilde Q(v_0,\ell)\coloneqq Q\bigl(v_0-(1,\dots,1),\,(\ell_1+2,\dots,\ell_D+2)\bigr).
\end{equation}
\end{sdefinition}

We next define the configurations and the paths on a box that we use in the proofs.

\begin{sdefinition}[Locally flat configurations and monotone paths]
\label{deff:gauge-localflat}
A configuration $\mathbf g=(g_e)_{e\in E(v_0,\ell)}$ on the interior edges of a box $Q(v_0,\ell)$ is \emph{locally flat} if it satisfies the plaquette condition $g_{\partial p}=1$ at every plaquette $p$ whose four vertices lie in $Q(v_0,\ell)$.

A \emph{monotone path} from the corner $v_0$ to a vertex $v\in Q(v_0,\ell)$ is a sequence of interior edges $e_1,\dots,e_n$ in which $e_1$ starts at $v_0$, each edge starts at the endpoint of the previous one, and $e_n$ ends at $v$.
Every edge of the path is traversed along its orientation.
\end{sdefinition}

We next show that a locally flat configuration on a box is a pure gauge.

\begin{slem}[Pure gauge form on a box]
\label{lemm:box}
Let $\mathbf g$ be a locally flat configuration on a box $Q(v_0,\ell)$.
\begin{enumerate}[\upshape (a)]
\item For every vertex $v\in Q(v_0,\ell)$, any two monotone paths $e_1,\dots,e_n$ and $e'_1,\dots,e'_n$ from $v_0$ to $v$ give the same element of $G$,
\begin{equation}
 g_{e_1}g_{e_2}\cdots g_{e_n}=g_{e'_1}g_{e'_2}\cdots g_{e'_n}.
 \label{eq:gauge-path}
\end{equation}
We write $P_v$ for this element, and we have $P_{v_0}=1$.
\item The configuration has the form
\begin{equation}
 g_{e_{v,i}}=P_v^{-1}P_{v+\hat\imath}\qquad(e_{v,i}\in E(v_0,\ell)).
 \label{eq:gauge-pure}
\end{equation}
Equivalently, the gauge transformation by the elements $h_v\coloneqq P_v$ makes the configuration trivial on the box,
\begin{equation}
 h_v\,g_{e_{v,i}}\,h_{v+\hat\imath}^{-1}=1\qquad(e_{v,i}\in E(v_0,\ell)).
 \label{eq:gauge-trivial}
\end{equation}
\item Conversely, for every choice of elements $P_v\in G$ on the vertices $v\in Q(v_0,\ell)$, \cref{eq:gauge-pure} defines a locally flat configuration on $Q(v_0,\ell)$.
\end{enumerate}
\end{slem}
\begin{figure}[t]
\centering
\begin{tikzpicture}[x=1.1cm,y=1.1cm,every node/.style={font=\small}]
  \path[solid strip] (2,1) rectangle (3,2);
  \foreach \x in {0,...,4}{\draw[lattice grid] (\x,0) -- (\x,3);}
  \foreach \y in {0,...,3}{\draw[lattice grid] (0,\y) -- (4,\y);}
  \draw[black,line width=1.6pt] (0,0) -- (1,0) -- (1,1) -- (2,1);
  \draw[black,line width=1.6pt] (3,2) -- (3,3) -- (4,3);
  \draw[MplBlue,line width=1.6pt,-{Stealth[length=5pt]}] (2,1) -- (2.6,1);
  \draw[MplBlue,line width=1.6pt] (2,1) -- (3,1);
  \draw[MplBlue,line width=1.6pt,-{Stealth[length=5pt]}] (3,1) -- (3,1.6);
  \draw[MplBlue,line width=1.6pt] (3,1) -- (3,2);
  \draw[MplRed,line width=1.6pt,dashed,-{Stealth[length=5pt]}] (2,1) -- (2,1.6);
  \draw[MplRed,line width=1.6pt,dashed] (2,1) -- (2,2);
  \draw[MplRed,line width=1.6pt,dashed,-{Stealth[length=5pt]}] (2,2) -- (2.6,2);
  \draw[MplRed,line width=1.6pt,dashed] (2,2) -- (3,2);
  \foreach \p in {(0,0),(2,1),(3,1),(2,2),(3,2),(4,3)}{\fill \p circle (2.2pt);}
  \node[anchor=north east] at (0,0) {$v_0$};
  \node[anchor=south west] at (4,3) {$v$};
  \node[anchor=north east,inner sep=2pt] at (2,1) {$u$};
  \node[anchor=north west,inner sep=2pt] at (3,1) {$u+\hat\imath$};
  \node[anchor=south east,inner sep=2pt] at (2,2) {$u+\hat\jmath$};
  \node at (2.5,1.5) {$p_{u,ij}$};
  \node[anchor=north] at (2.5,0.95) {$e_{u,i}$};
  \node[anchor=west] at (3.05,1.5) {$e_{u+\hat\imath,j}$};
  \node[anchor=east] at (1.95,1.5) {$e_{u,j}$};
  \node[anchor=south] at (2.5,2.05) {$e_{u+\hat\jmath,i}$};
  \draw[-{Stealth[length=4pt]},line width=0.4pt] (-1.9,0.2) -- (-1.1,0.2) node[right=1pt] {$i$};
  \draw[-{Stealth[length=4pt]},line width=0.4pt] (-1.9,0.2) -- (-1.9,1.0) node[above=1pt] {$j$};
\end{tikzpicture}
\caption{Two monotone paths from $v_0$ to $v$ that differ by one exchange at the vertex $u$. The first path (solid) traverses $e_{u,i}$ and then $e_{u+\hat\imath,j}$, and the second path (dashed) traverses $e_{u,j}$ and then $e_{u+\hat\jmath,i}$. The four edges form the boundary of the plaquette $p_{u,ij}$ (shaded).}
\label{fig:path}
\end{figure}
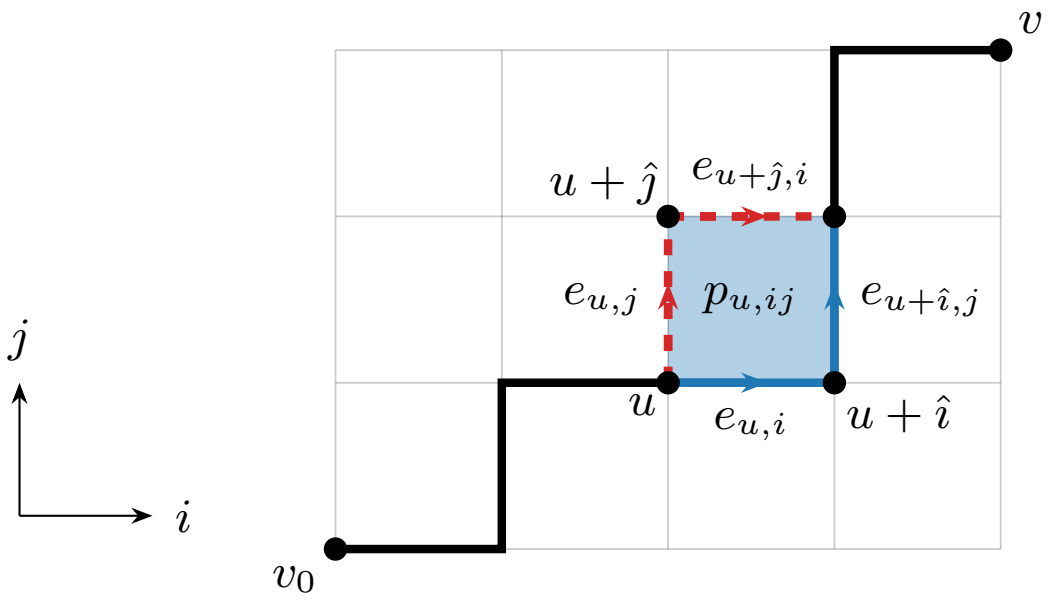
\begin{proof}
(a) Let $v=v_0+x$ with $0\le x_i\le\ell_i-1$.
A monotone path from $v_0$ to $v$ contains $x_i$ edges of direction $i$ for every $i$.
The path is specified by the directions of its successive edges,
\begin{equation}
 (i_1,i_2,\dots,i_n),\qquad n=\sum_{i=1}^Dx_i,
\end{equation}
and each direction $i$ appears $x_i$ times in this sequence.
Two such sequences are related by a succession of exchanges of two adjacent entries,
\begin{equation}
 (\dots,i,j,\dots)\longrightarrow(\dots,j,i,\dots).
\end{equation}
We therefore show that one exchange leaves the product unchanged (Fig.~\ref{fig:path}).
Let $u$ be the vertex at which the two exchanged edges start.
The exchange replaces the edges $e_{u,i}$ and $e_{u+\hat\imath,j}$ by the edges $e_{u,j}$ and $e_{u+\hat\jmath,i}$.
The products $P_v$ and $P'_v$ along the paths before and after the exchange are
\begin{align}
 P_v&=P_u\,g_{e_{u,i}}\,g_{e_{u+\hat\imath,j}}\cdots,\\
 P'_v&=P_u\,g_{e_{u,j}}\,g_{e_{u+\hat\jmath,i}}\cdots,
\end{align}
where $P_u$ is the product along the common part of the paths from $v_0$ to $u$, and the dots are the product along their common part from $u+\hat\imath+\hat\jmath$ to $v$.
The common factors on the right cancel in the ratio, and we obtain
\begin{equation}
 P_v{P'_v}^{-1}
 =P_u\,g_{e_{u,i}}\,g_{e_{u+\hat\imath,j}}\,g_{e_{u+\hat\jmath,i}}^{-1}\,g_{e_{u,j}}^{-1}\,P_u^{-1}
 =P_u\,g_{\partial p}\,P_u^{-1}
\end{equation}
for the plaquette $p=p_{u,ij}$.
The four vertices of $p$ lie in $Q(v_0,\ell)$, and the plaquette condition $g_{\partial p}=1$ therefore gives $P_v=P'_v$.
The path from $v_0$ to $v_0$ has no edges, which gives $P_{v_0}=1$.

(b) Appending the edge $e_{v,i}$ to a monotone path from $v_0$ to $v$ gives a monotone path from $v_0$ to $v+\hat\imath$, and therefore
\begin{equation}
 P_{v+\hat\imath}=P_v\,g_{e_{v,i}}.
 \label{eq:gauge-append}
\end{equation}
Multiplying \cref{eq:gauge-append} by $P_v^{-1}$ from the left gives \cref{eq:gauge-pure}.
Multiplying \cref{eq:gauge-append} by $P_{v+\hat\imath}^{-1}$ from the right gives
\begin{equation}
 1=P_v\,g_{e_{v,i}}\,P_{v+\hat\imath}^{-1}=h_v\,g_{e_{v,i}}\,h_{v+\hat\imath}^{-1},
\end{equation}
which is \cref{eq:gauge-trivial}.

(c) The configuration defined by \cref{eq:gauge-pure} satisfies $g_{\partial p}=P_v^{-1}P_{v+\hat\imath}\,\allowbreak P_{v+\hat\imath}^{-1}P_{v+\hat\imath+\hat\jmath}\,\allowbreak P_{v+\hat\imath+\hat\jmath}^{-1}P_{v+\hat\jmath}\,\allowbreak P_{v+\hat\jmath}^{-1}P_v=1$ at every plaquette $p=p_{v,ij}$ in $Q(v_0,\ell)$.
\end{proof}

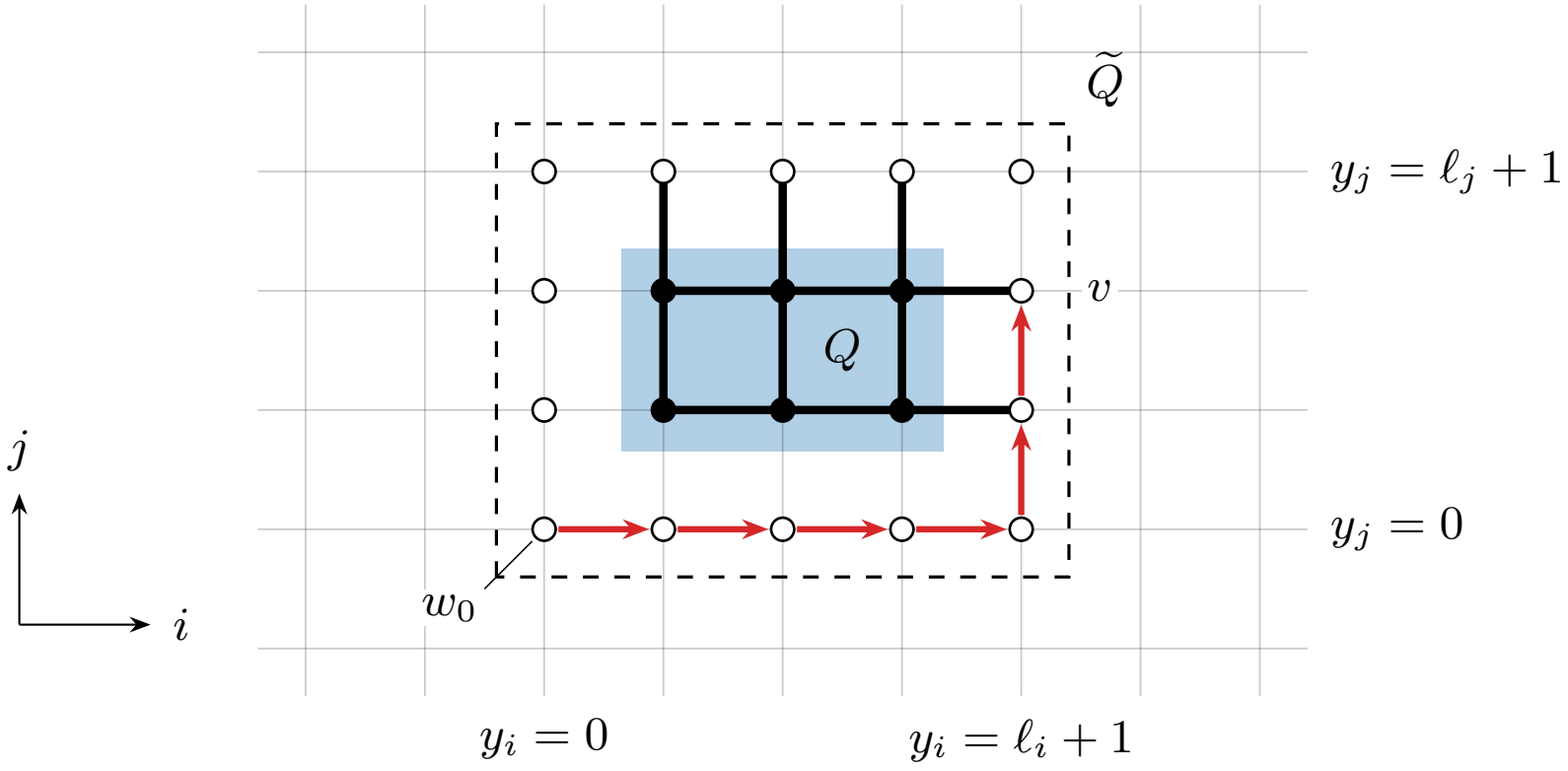
\begin{figure}[t]
\centering
\begin{tikzpicture}[x=0.8cm,y=0.8cm,every node/.style={font=\small}]
  \path[solid strip] (2.65,1.65) rectangle (5.35,3.35);
  \foreach \x in {0,...,8}{\draw[lattice grid] (\x,-0.4) -- (\x,5.4);}
  \foreach \y in {0,...,5}{\draw[lattice grid] (-0.4,\y) -- (8.4,\y);}
  \draw[dashed,line width=0.6pt] (1.6,0.6) rectangle (6.4,4.4);
  \foreach \x in {3,4,5}{\foreach \y in {2,3}{
    \draw[line width=1.6pt] (\x,\y) -- (\x+1,\y);
    \draw[line width=1.6pt] (\x,\y) -- (\x,\y+1);}}
  \foreach \x in {2,...,6}{\foreach \y in {1,...,4}{\filldraw[fill=white,draw=black,line width=0.5pt] (\x,\y) circle (2.2pt);}}
  \foreach \x in {3,4,5}{\foreach \y in {2,3}{\fill (\x,\y) circle (2.2pt);}}
  \node[fill=StripBlue,inner sep=1pt] at (4.5,2.5) {$Q$};
  \node[anchor=south west] at (6.4,4.4) {$\widetilde Q$};
  \foreach \x in {2,...,5}{\draw[MplRed,line width=1.2pt,-{Stealth[length=5pt]}] (\x+0.12,1) -- (\x+0.88,1);}
  \foreach \y in {1,2}{\draw[MplRed,line width=1.2pt,-{Stealth[length=5pt]}] (6,\y+0.12) -- (6,\y+0.88);}
  \node[anchor=north east,fill=white,inner sep=1pt] at (1.5,0.5) {$w_0$};
  \draw[line width=0.3pt] (1.5,0.5) -- (1.9,0.9);
  \node[anchor=west,fill=white,inner sep=1pt] at (6.5,3) {$v$};
  \node[anchor=north] at (2,-0.45) {$y_i=0$};
  \node[anchor=north] at (6,-0.45) {$y_i=\ell_i+1$};
  \node[anchor=west] at (8.45,1) {$y_j=0$};
  \node[anchor=west] at (8.45,4) {$y_j=\ell_j+1$};
  \draw[-{Stealth[length=4pt]},line width=0.4pt] (-2.4,0.2) -- (-1.3,0.2) node[right=1pt] {$i$};
  \draw[-{Stealth[length=4pt]},line width=0.4pt] (-2.4,0.2) -- (-2.4,1.3) node[above=1pt] {$j$};
\end{tikzpicture}
\caption{Box $Q$ (filled dots) and its extended box $\widetilde Q$ (all dots inside the dashed line) for $D=2$. The open dots form the shell $\widetilde Q\setminus Q$. The thick lines are the edges that start at the vertices of $Q$, on which an operator supported on $Q$ acts. All of them are interior edges of $\widetilde Q$. The corner $w_0$ and the coordinates $y$ are those of the proof of \lemm{gauge-equiv}. The arrows show the path of case (ii) from $w_0$ to a vertex $v$ of the shell with $y_i=\ell_i+1$.}
\label{fig:box}
\end{figure}

We now show that unions of boxes that are sufficiently far apart are correctable.
Reference~\cite{Cui_2020} gives a related result in two dimensions.
We first consider a single box $Q$ and its extended box $\widetilde Q$.
The \emph{shell} of the extended box is the set $\widetilde Q\setminus Q$ of its vertices outside $Q$ (Fig.~\ref{fig:box}).
We show that two locally flat configurations that agree on the edges that start in the shell differ by a gauge transformation that is trivial on the shell.

\begin{slem}[Flat configurations with the same boundary values]
\label{lemm:gauge-equiv}
Let $Q$ be a box with side lengths at most $L-3$.
Let $\mathbf g$ and $\mathbf g'$ be locally flat configurations on the extended box $\widetilde Q$ such that $g_e=g'_e$ for every interior edge $e$ that starts in the shell.
Then there are elements $h_v\in G$ on the vertices $v\in\widetilde Q$, with $h_v=1$ on the shell, such that
\begin{equation}
 g_{e_{v,i}}=h_v\,g'_{e_{v,i}}\,h_{v+\hat\imath}^{-1}
 \label{eq:gauge-h}
\end{equation}
for every interior edge $e_{v,i}$ of $\widetilde Q$.
\end{slem}

\begin{proof}
Let $P_v$ and $P'_v$ be the elements of \lemm{box} on $\widetilde Q$ for $\mathbf g$ and $\mathbf g'$, and let $h_v\coloneqq P_v^{-1}P'_v$.
Equation~\eqref{eq:gauge-pure} for the two configurations gives
\begin{equation}
 h_v\,g'_{e_{v,i}}\,h_{v+\hat\imath}^{-1}
 =P_v^{-1}P'_v\cdot(P'_v)^{-1}P'_{v+\hat\imath}\cdot(P'_{v+\hat\imath})^{-1}P_{v+\hat\imath}
 =P_v^{-1}P_{v+\hat\imath}=g_{e_{v,i}}
\end{equation}
on the interior edges of $\widetilde Q$, which is \cref{eq:gauge-h}.

It remains to show that $P_v=P'_v$ for every vertex $v$ of the shell.
Let $w_0$ be the corner of $\widetilde Q$ and $\ell_i$ the side lengths of $Q$, so that
\begin{align}
 \widetilde Q&=\{w_0+y\mid 0\le y_i\le\ell_i+1\ \text{for all $i$}\},\\
 Q&=\{w_0+y\mid 1\le y_i\le\ell_i\ \text{for all $i$}\}.
\end{align}
For a vertex $v=w_0+y$ of the shell, at least one coordinate therefore takes the value $y_i=0$ or $y_i=\ell_i+1$.
We fix such a direction $i$ and choose a monotone path from $w_0$ to $v$ as follows.
\begin{enumerate}[\upshape (i)]
\item If $y_i=0$, we can take a monotone path that traverses the edges of the directions $j\ne i$ in increasing order of $j$. This path uses no edge of direction $i$ and stays in the face $y_i=0$ of $\widetilde Q$.
\item If $y_i=\ell_i+1$, we can take a monotone path that first traverses the $\ell_i+1$ edges of direction $i$ and then continues as in (i).
The first part keeps the other coordinates at $0$ and stays in the face $y_j=0$ for a direction $j\ne i$, which exists since $D\ge2$.
The second part uses no edge of direction $i$ and stays in the face $y_i=\ell_i+1$.
\end{enumerate}
In both cases, the path stays in the shell, so that each of its edges $e_1,\dots,e_n$ starts in the shell and satisfies $g_{e_k}=g'_{e_k}$.
We obtain
\begin{equation}
 P_v=g_{e_1}\cdots g_{e_n}=g'_{e_1}\cdots g'_{e_n}=P'_v,
\end{equation}
and therefore $h_v=P_v^{-1}P'_v=1$.
\end{proof}

We now extend \lemm{gauge-equiv} to the union of several boxes.
We call boxes $Q_1,\dots,Q_n$ with side lengths at most $L-3$ \emph{separated} if their extended boxes $\widetilde Q_1,\dots,\widetilde Q_n$ do not overlap.
We show two properties of flat configurations under gauge transformations.

\begin{slem}[Gauge transformations on separated boxes]
\label{lemm:gauge-glue}
Let $Q=\bigcup_{\alpha=1}^nQ_\alpha$ be the union of separated boxes $Q_1,\dots,Q_n$.
Let $E_Q\coloneqq\{e_{v,i}\mid v\in Q,\ 1\le i\le D\}$ be the set of edges contained in the sites of $Q$, and let $\widetilde E_Q$ be the set of interior edges of the extended boxes $\widetilde Q_1,\dots,\widetilde Q_n$.
\begin{enumerate}[\upshape (a)]
\item Let $\mathbf g,\mathbf g'\in G^{\abs{E}}$ be flat configurations such that $g_e=g'_e$ for every edge $e\notin E_Q$.
Then there is a unique $\mathbf h\in G^{\abs{\Lambda}}$ with $h_v=1$ for all $v\notin Q$ such that $\mathbf g=\mathbf h\cdot\mathbf g'$.
\item For every flat configuration $\mathbf g\in G^{\abs{E}}$, there is $\mathbf h\in G^{\abs{\Lambda}}$ such that $(\mathbf h\cdot\mathbf g)_e=1$ for every edge $e\in\widetilde E_Q$.
\end{enumerate}
\end{slem}
\begin{proof}
(a) The edges that start in the shell of an extended box $\widetilde Q_\alpha$ are not in $E_Q$, so that $\mathbf g$ and $\mathbf g'$ agree on them.
Let $h^{(\alpha)}_v$ be the elements of \lemm{gauge-equiv} on $\widetilde Q_\alpha$, which equal $1$ on the shell.
Since the extended boxes do not overlap, we can set $h_v\coloneqq h^{(\alpha)}_v$ for $v\in\widetilde Q_\alpha$ and $h_v\coloneqq1$ for the vertices $v$ outside all extended boxes.
Equation~\eqref{eq:gauge-h} on the interior edges of the extended boxes, and $h_v=1$ at both endpoints of every other edge, give $\mathbf h\cdot\mathbf g'=\mathbf g$.
By construction, $h_v=1$ for all $v\notin Q$.

For the uniqueness of this gauge transformation, we note that a gauge transformation $\mathbf u$ with $\mathbf u\cdot\mathbf g'=\mathbf g'$ satisfies $u_{v+\hat\imath}=g'^{-1}_{e_{v,i}}\,u_v\,g'_{e_{v,i}}$ on every edge and is therefore trivial if $u_v=1$ at one vertex.
Two such elements $\mathbf h$ and $\mathbf k$ give a gauge transformation $u_v\coloneqq k_v^{-1}h_v$ of this kind with $u_v=1$ for all $v\notin Q$, so that $\mathbf h=\mathbf k$.

(b) Let $h^{(\alpha)}_v$ be the elements of \lemm{box}(b) for $\mathbf g$ on the extended box $\widetilde Q_\alpha$, which make the configuration trivial on $\widetilde Q_\alpha$.
We again set $h_v\coloneqq h^{(\alpha)}_v$ for $v\in\widetilde Q_\alpha$ and $h_v\coloneqq1$ for the vertices $v$ outside all extended boxes.
On the interior edges of each $\widetilde Q_\alpha$, \cref{eq:gauge-trivial} then gives $(\mathbf h\cdot\mathbf g)_e=1$.
\end{proof}

We now compute the matrix elements between code states of an operator supported on the union of separated boxes.
In the sums below, the condition ``flat'' after the colon restricts a sum over the configurations $\mathbf g\in G^{\abs{E}}$ on all edges to the flat configurations, which satisfy $g_{\partial p}=1$ for all plaquettes $p$.

\begin{slem}[Matrix elements between code states]
\label{lemm:gauge-lambda}
Let $Q=\bigcup_{\alpha=1}^nQ_\alpha$ be the union of separated boxes $Q_1,\dots,Q_n$, and let $O$ be an operator supported on $Q$.
We define a function $\lambda$ of the flat configurations $\mathbf g\in G^{\abs{E}}$ by
\begin{equation}
 \lambda(\mathbf g)\coloneqq\sum_{\mathbf g'\in G^{\abs{E}}:\,\mathrm{flat}}\mel{\mathbf g}{O}{\mathbf g'}.
 \label{eq:gauge-k-def}
\end{equation}
Then all code states $\ket\phi,\ket\psi\in\mH_{\rm c}$ satisfy
\begin{equation}
 \mel{\phi}{O}{\psi}=\sum_{\mathbf g\in G^{\abs{E}}:\,\mathrm{flat}}\overline{\phi(\mathbf g)}\,\lambda(\mathbf g)\,\psi(\mathbf g),
 \label{eq:gauge-k}
\end{equation}
where $\psi(\mathbf g)\coloneqq\langle\mathbf g|\psi\rangle$ and $\phi(\mathbf g)\coloneqq\langle\mathbf g|\phi\rangle$.
\end{slem}
\begin{proof}
Since $B_p\ket\psi=\ket\psi$ for all plaquettes $p$, we can expand $\ket\psi$ as a superposition of flat configurations,
\begin{equation}
 \ket\psi=\sum_{\mathbf g'\in G^{\abs{E}}:\,\mathrm{flat}}\psi(\mathbf g')\ket{\mathbf g'}.
 \label{eq:gauge-expand}
\end{equation}
Since $A_{\mathbf h}\ket\psi=\ket\psi$ for all gauge transformations $A_{\mathbf h}$, the coefficients satisfy $\psi(\mathbf h\cdot\mathbf g')=\psi(\mathbf g')$ for all $\mathbf h\in G^{\abs{\Lambda}}$.
The expansion in \cref{eq:gauge-expand} gives
\begin{equation}
 \mel{\phi}{O}{\psi}
 =\sum_{\mathbf g,\mathbf g'\in G^{\abs{E}}:\,\mathrm{flat}}\overline{\phi(\mathbf g)}\,\mel{\mathbf g}{O}{\mathbf g'}\,\psi(\mathbf g').
\end{equation}
Since $O$ is supported on $Q$, the matrix element $\mel{\mathbf g}{O}{\mathbf g'}$ vanishes unless $\mathbf g'$ agrees with $\mathbf g$ outside the set $E_Q$ of \lemm{gauge-glue}.
Such a flat configuration $\mathbf g'$ satisfies $\mathbf g=\mathbf h\cdot\mathbf g'$ for some $\mathbf h\in G^{\abs{\Lambda}}$ by \lemm{gauge-glue}(a), which gives $\psi(\mathbf g)=\psi(\mathbf h\cdot\mathbf g')=\psi(\mathbf g')$.
We can therefore replace $\psi(\mathbf g')$ by $\psi(\mathbf g)$ in the sum, and the sum over $\mathbf g'$ acts only on the matrix element,
\begin{equation}
 \mel{\phi}{O}{\psi}
 =\sum_{\mathbf g\in G^{\abs{E}}:\,\mathrm{flat}}\overline{\phi(\mathbf g)}\,\Bigl(\sum_{\mathbf g'\in G^{\abs{E}}:\,\mathrm{flat}}\mel{\mathbf g}{O}{\mathbf g'}\Bigr)\,\psi(\mathbf g).
\end{equation}
The sum in the parentheses is $\lambda(\mathbf g)$, which gives \cref{eq:gauge-k}.
\end{proof}

The matrix elements between code states are thus determined by the function $\lambda$.
We show two properties of this function.

\begin{slem}[Properties of the function $\lambda$]
\label{lemm:gauge-lambda-prop}
Let $Q=\bigcup_{\alpha=1}^nQ_\alpha$ be the union of separated boxes $Q_1,\dots,Q_n$, and let $\widetilde E_Q$ be the set of interior edges of the extended boxes $\widetilde Q_1,\dots,\widetilde Q_n$.
For an operator $O$, let $\lambda(\mathbf g)=\sum_{\mathbf g''\in G^{\abs{E}}:\,\mathrm{flat}}\mel{\mathbf g}{O}{\mathbf g''}$ be the function of \cref{eq:gauge-k-def} on the flat configurations $\mathbf g\in G^{\abs{E}}$.
We write $\mathbf g_{\rm in}$ for the values of a configuration $\mathbf g$ on the edges of $\widetilde E_Q$.
\begin{enumerate}[\upshape (a)]
\item If $O$ is supported on $Q$, then $\lambda(\mathbf g)$ depends on $\mathbf g$ only through $\mathbf g_{\rm in}$.
\item If $O$ commutes with all gauge transformations $A_{\mathbf h}$, then $\lambda(\mathbf h\cdot\mathbf g)=\lambda(\mathbf g)$ for every flat configuration $\mathbf g\in G^{\abs{E}}$ and every $\mathbf h\in G^{\abs{\Lambda}}$.
\end{enumerate}
\end{slem}
\begin{proof}
(a) Let $E_Q$ be the set of edges that start at the vertices of $Q$.
Since $O$ is supported on $Q$, the matrix element $\mel{\mathbf g}{O}{\mathbf g''}$ vanishes unless $\mathbf g''$ agrees with $\mathbf g$ outside $E_Q$.
By \lemm{gauge-glue}(a), such a flat configuration has the form $\mathbf g''=\mathbf h\cdot\mathbf g$ for a unique $\mathbf h$ with $h_v=1$ for all $v\notin Q$.
Conversely, $\mathbf h\cdot\mathbf g$ is flat for every $\mathbf h$.
We can therefore replace the sum over $\mathbf g''$ in \cref{eq:gauge-k-def} by a sum over these gauge transformations.

We split a configuration $\mathbf g$ into its values $\mathbf g_{\rm in}$ on the edges of $\widetilde E_Q$ and its values $\mathbf g_{\rm out}$ on the other edges,
\begin{equation}
 \ket{\mathbf g}=\ket{\mathbf g_{\rm in}}\otimes\ket{\mathbf g_{\rm out}},\qquad
 \ket{\mathbf g_{\rm in}}\in\bigotimes_{e\in\widetilde E_Q}\mH^{(e)},\qquad
 \ket{\mathbf g_{\rm out}}\in\bigotimes_{e\notin\widetilde E_Q}\mH^{(e)}.
\end{equation}
A gauge transformation with $h_v=1$ for all $v\notin Q$ changes only the values on the edges with an endpoint in $Q$, which belong to $\widetilde E_Q$, so that $\ket{\mathbf h\cdot\mathbf g}=\ket{\mathbf h\cdot\mathbf g_{\rm in}}\otimes\ket{\mathbf g_{\rm out}}$.
Since $O$ also acts only on edges of $\widetilde E_Q$, we obtain
\begin{equation}
 \lambda(\mathbf g)
 =\sum_{\mathbf h\in G^{\abs{\Lambda}}:\,h_v=1\,(v\notin Q)}\mel{\mathbf g}{O}{\mathbf h\cdot\mathbf g}
 =\sum_{\mathbf h\in G^{\abs{\Lambda}}:\,h_v=1\,(v\notin Q)}\mel{\mathbf g_{\rm in}}{O}{\mathbf h\cdot\mathbf g_{\rm in}},
 \label{eq:gauge-k-local}
\end{equation}
which contains $\mathbf g$ only through $\mathbf g_{\rm in}$.

(b) We compute
\begin{equation}
\begin{aligned}
 \lambda(\mathbf h\cdot\mathbf g)
 &=\sum_{\mathbf g''\in G^{\abs{E}}:\,\mathrm{flat}}\mel{\mathbf h\cdot\mathbf g}{O}{\mathbf g''}
 =\sum_{\mathbf g''\in G^{\abs{E}}:\,\mathrm{flat}}\mel{\mathbf h\cdot\mathbf g}{O}{\mathbf h\cdot\mathbf g''}\\
 &=\sum_{\mathbf g''\in G^{\abs{E}}:\,\mathrm{flat}}\mel{\mathbf g}{A_{\mathbf h}^\dagger OA_{\mathbf h}}{\mathbf g''}
 =\sum_{\mathbf g''\in G^{\abs{E}}:\,\mathrm{flat}}\mel{\mathbf g}{O}{\mathbf g''}
 =\lambda(\mathbf g).
\end{aligned}
 \label{eq:gauge-k-inv}
\end{equation}
The second equality relabels the sum, since $\mathbf g''\mapsto\mathbf h\cdot\mathbf g''$ is a permutation of the flat configurations.
The third equality uses $A_{\mathbf h}\ket{\mathbf g}=\ket{\mathbf h\cdot\mathbf g}$, and the fourth uses that $O$ commutes with $A_{\mathbf h}$.
\end{proof}

We now show that the union of separated boxes is correctable.

\begin{slem}[Separated boxes]
\label{lemm:correctable}
Let $Q=\bigcup_{\alpha=1}^nQ_\alpha$ be the union of separated boxes $Q_1,\dots,Q_n$.
Then $Q$ is correctable.
\end{slem}
\begin{proof}
Let $O$ be an operator supported on $Q$.
We average $O$ over the gauge transformations $A_{\mathbf h}$ on the whole lattice $\Lambda$ and call the result
\begin{equation}
 O_{\rm av}\coloneqq\frac{1}{\abs{G}^{\abs{\Lambda}}}\sum_{\mathbf h\in G^{\abs{\Lambda}}}A_{\mathbf h}OA_{\mathbf h}^\dagger
\end{equation}
the \emph{gauge average} of $O$.
Each $A_{\mathbf h}$ is a product of unitaries on single edges, so that $O_{\rm av}$ is supported on $Q$ by \lemm{spread}(d).
The operator $O_{\rm av}$ commutes with all $A_{\mathbf h}$, and $A_{\mathbf h}J=J$ gives $J^\dagger OJ=J^\dagger O_{\rm av}J$.

Let $\lambda$ be the function of \cref{eq:gauge-k-def} for the operator $O_{\rm av}$, and let $\mathbf g\in G^{\abs{E}}$ be a flat configuration.
By \lemm{gauge-glue}(b), there is $\mathbf h\in G^{\abs{\Lambda}}$ such that $\mathbf h\cdot\mathbf g$ equals $1$ on every edge of $\widetilde E_Q$.
In the notation of \lemm{gauge-lambda-prop}, this is $(\mathbf h\cdot\mathbf g)_{\rm in}=\mathbf 1_{\rm in}$, where $\mathbf 1$ is the configuration that has the identity on every edge.
We obtain
\begin{equation}
 \lambda(\mathbf g)=\lambda(\mathbf h\cdot\mathbf g)=\lambda(\mathbf 1)\eqqcolon\lambda_0.
\end{equation}
The first equality is \lemm{gauge-lambda-prop}(b).
Since $\lambda$ depends on a configuration only through its values on $\widetilde E_Q$ by \lemm{gauge-lambda-prop}(a), we can replace $\mathbf h\cdot\mathbf g$ by $\mathbf 1$, which gives the second equality.
With $\lambda(\mathbf g)=\lambda_0$, \lemm{gauge-lambda} gives
\begin{equation}
 \mel{\phi}{O_{\rm av}}{\psi}=\lambda_0\sum_{\mathbf g\in G^{\abs{E}}:\,\mathrm{flat}}\overline{\phi(\mathbf g)}\,\psi(\mathbf g)=\lambda_0\,\langle\phi|\psi\rangle
\end{equation}
for all code states $\ket\phi$ and $\ket\psi$.
Since $J$ maps $\mH$ isometrically onto $\mH_{\rm c}$, this is $J^\dagger OJ=J^\dagger O_{\rm av}J=\lambda_0I$, and the set $Q$ is correctable.
\end{proof}

\subsection{Cleaning sequence and relative Clifford hierarchy bound}

We now combine the results of the previous subsections.
The transversal logical operators that generate $\mR_G$ can be moved to any hyperplane or line of the lattice, and the unions of separated boxes are correctable.
We use these two properties to construct a cleaning sequence of length $D$ for $\mR_G$ when $L$ is sufficiently large compared with the spread $s$, and we obtain the relative Clifford hierarchy bound from \corr{partition}.

The construction uses boxes whose sides are taken from a fixed set of intervals.
We first show that such boxes are separated.

\begin{slem}[Products of intervals]
\label{lemm:interval-boxes}
Let $K_1,\dots,K_n$ with $n\ge2$ be intervals of $\mbZ_L$ such that at least two points of $\mbZ_L$ lie between any two neighboring intervals.
For a map $f$ from $\{1,\dots,D\}$ to $\{1,\dots,n\}$, let $Q_f\coloneqq\prod_{i=1}^DK_{f(i)}$ be the Cartesian product of the intervals, that is, the box with the side $K_{f(i)}$ in direction $i$.
Then the boxes $Q_f$ for different maps $f$ are separated.
\end{slem}

\begin{proof}
Let $\widetilde K_j$ be the interval $K_j$ extended by one point on each side.
Since at least two points lie between any two neighboring intervals, the extended intervals $\widetilde K_1,\dots,\widetilde K_n$ do not overlap.

The definition of separated boxes requires side lengths of at most $L-3$.
Each side of $Q_f$ is one of the intervals $K_j$.
Since $n\ge2$, the points of $\mbZ_L$ outside $K_j$ contain the two gaps next to $K_j$, which have at least two points each, and at least one point of another interval.
The side lengths of $Q_f$ are therefore at most $L-5$ and satisfy this requirement.

The extended box of $Q_f$ is $\widetilde Q_f=\prod_{i=1}^D\widetilde K_{f(i)}$.
Two different maps $f$ and $f'$ satisfy $f(i)\neq f'(i)$ for some direction $i$, so that the sides $\widetilde K_{f(i)}$ and $\widetilde K_{f'(i)}$ of the two extended boxes in this direction do not overlap.
The extended boxes $\widetilde Q_f$ and $\widetilde Q_{f'}$ therefore do not overlap.
\end{proof}

We now state the main result of this section.

\begin{sthm}[Quantum doubles]
\label{thrm:gauge}
Let $G$ be a finite group and $D\ge2$, and let $U$ be a code-preserving unitary with spread at most $s$.
If $L\ge(2^{D+1}-2)s+3D$, the group $\mR_G$ has a cleaning sequence of length $D$ and spread $s$, and $\overline U\in\mC_D(\mR_G)$.
\end{sthm}

\begin{figure}[t]
\centering
\begin{tikzpicture}[x=0.03\columnwidth,y=0.03\columnwidth,
  every node/.style={font=\small},
  dim/.style={{Bar[width=3pt]}-{Bar[width=3pt]},line width=0.4pt}]
  \foreach \i in {0,...,11}{\draw[lattice grid] (\i,0) -- (\i,11); \draw[lattice grid] (0,\i) -- (11,\i);}
  \path[solid strip] (0.75,0.75) rectangle (3.25,3.25);
  \path[solid strip] (5.75,5.75) rectangle (10.25,10.25);
  \path[hatched strip] (0.75,5.75) rectangle (3.25,10.25);
  \path[hatched strip] (5.75,0.75) rectangle (10.25,3.25);
  \draw[line width=0.5pt] (0.75,0.75) rectangle (3.25,3.25);
  \draw[line width=0.5pt] (5.75,5.75) rectangle (10.25,10.25);
  \draw[line width=0.5pt] (0.75,5.75) rectangle (3.25,10.25);
  \draw[line width=0.5pt] (5.75,0.75) rectangle (10.25,3.25);
  \draw[dashed,line width=0.5pt] (-0.35,-0.35) rectangle (4.35,4.35);
  \draw[dashed,line width=0.5pt] (4.65,4.65) rectangle (11.35,11.35);
  \draw[dashed,line width=0.5pt] (-0.35,4.65) rectangle (4.35,11.35);
  \draw[dashed,line width=0.5pt] (4.65,-0.35) rectangle (11.35,4.35);
  \draw[support line] (2,-0.5) -- (2,11.5);
  \draw[support line] (-0.5,2) -- (11.5,2);
  \draw[support line] (8,-0.5) -- (8,11.5);
  \draw[support line] (-0.5,8) -- (11.5,8);
  \node[anchor=south] at (2,11.5) {$H(t_1)$};
  \node[anchor=south] at (8,11.5) {$H(t_2)$};
  \node[anchor=west] at (11.5,2) {$H(t_1)$};
  \node[anchor=west] at (11.5,8) {$H(t_2)$};
  \draw[line width=0.6pt] (-0.5,-0.5) rectangle (11.5,11.5);
  \draw[-{Stealth[length=4pt]},line width=0.6pt] (4.2,-0.5) -- (4.8,-0.5);
  \draw[-{Stealth[length=4pt]},line width=0.6pt] (4.2,11.5) -- (4.8,11.5);
  \draw[-{Stealth[length=4pt] Stealth[length=4pt]},line width=0.6pt] (-0.5,4.0) -- (-0.5,5.0);
  \draw[-{Stealth[length=4pt] Stealth[length=4pt]},line width=0.6pt] (11.5,4.0) -- (11.5,5.0);
  \node[inner sep=1pt,fill=StripBlue] at (1.375,1.375) {$Q_{11}$};
  \node[inner sep=1pt,fill=StripBlue] at (6.875,6.875) {$Q_{22}$};
  \node[inner sep=1pt,fill=StripRed] at (1.375,6.875) {$Q_{12}$};
  \node[inner sep=1pt,fill=StripRed] at (6.875,1.375) {$Q_{21}$};
  \node[inner sep=1pt,fill=white] at (10.75,10.8) {$\widetilde Q_{22}$};
  \draw[dim] (1,-1.3) -- (3,-1.3);  \node[below] at (2,-1.3) {$K_1$};
  \draw[dim] (6,-1.3) -- (10,-1.3); \node[below] at (8,-1.3) {$K_2$};
  \draw[dim] (0,-2.7) -- (4,-2.7);  \node[below] at (2,-2.7) {$\widetilde K_1$};
  \draw[dim] (5,-2.7) -- (11,-2.7); \node[below] at (8,-2.7) {$\widetilde K_2$};
  \draw[dim] (-1.3,1) -- (-1.3,3);  \node[left] at (-1.3,2) {$K_1$};
  \draw[dim] (-1.3,6) -- (-1.3,10); \node[left] at (-1.3,8) {$K_2$};
  \draw[dim] (-3.2,0) -- (-3.2,4);  \node[left] at (-3.2,2) {$\widetilde K_1$};
  \draw[dim] (-3.2,5) -- (-3.2,11); \node[left] at (-3.2,8) {$\widetilde K_2$};
  \node[font=\scriptsize,anchor=north west,inner sep=1pt] at (2,-0.5) {$t_1$};
  \node[font=\scriptsize,anchor=north west,inner sep=1pt] at (8,-0.5) {$t_2$};
\end{tikzpicture}
\caption{Regions in the proof of \thrm{gauge} for $D=2$, $s=1$, and $L=12$ on the torus $(\mbZ_L)^2$. The thick lines are the sets $H(t_1)$ and $H(t_2)$. The solid rectangles are the boxes $Q_{jj'}=K_j\times K_{j'}$, and the dashed rectangles are their extended boxes, which do not overlap. The two hatched boxes form the intersection $\Omega_1\cap\Omega_2$.}
\label{fig:slabs}
\end{figure}
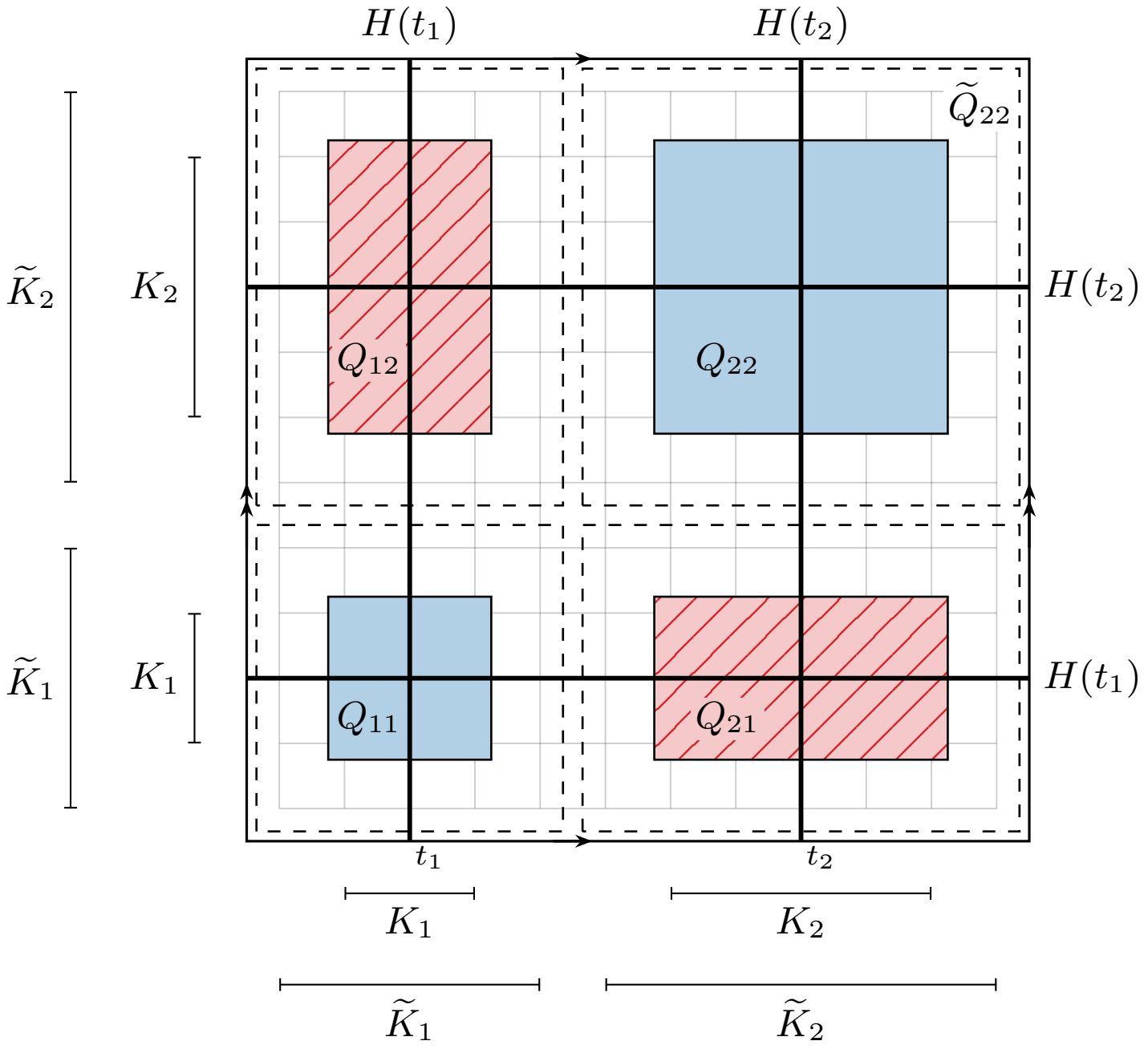

\begin{proof}
We construct the cleaning sequence from neighborhoods of hyperplanes (Fig.~\ref{fig:slabs}).
For a position $t\in\mbZ_L$, let $H_i(t)$ be the hyperplane orthogonal to direction $i$ at position $t$, and let $H(t)$ be the union of these $D$ hyperplanes,
\begin{equation}
 H_i(t)\coloneqq\{v\in\Lambda\mid v_i=t\},\qquad
 H(t)\coloneqq\bigcup_{i=1}^DH_i(t).
\end{equation}
We choose $D$ positions $t_1,\dots,t_D\in\mbZ_L$ and define
\begin{equation}
 \Omega_j\coloneqq N_{2^{j-1}s}\bigl(H(t_j)\bigr)=\bigcup_{i=1}^DN_{2^{j-1}s}\bigl(H_i(t_j)\bigr)\qquad(1\le j\le D).
\end{equation}
By the definition of the distance, the neighborhood of each hyperplane is
\begin{equation}
 N_{2^{j-1}s}\bigl(H_i(t_j)\bigr)=\{v\in\Lambda\mid v_i\in K_j\},
 \label{eq:gauge-slab}
\end{equation}
where $K_j\coloneqq\{x\in\mbZ_L\mid\abs{x-t_j}_L\le2^{j-1}s\}$ is the interval of $\mbZ_L$ with radius $2^{j-1}s$ around $t_j$.

We choose the positions $t_j$ such that at least two points of $\mbZ_L$ lie between any two neighboring intervals.
Such a choice exists, since the interval $K_j$ has at most $2^js+1$ points, and the $D$ intervals together with $D$ gaps of two points fit into $\mbZ_L$ by
\begin{equation}
 \sum_{j=1}^D\bigl[(2^js+1)+2\bigr]=(2^{D+1}-2)s+3D\le L.
\end{equation}
We show that $\Omega_1,\dots,\Omega_D$ then satisfy the two conditions of Definition~\ref{deff:cleanable}.

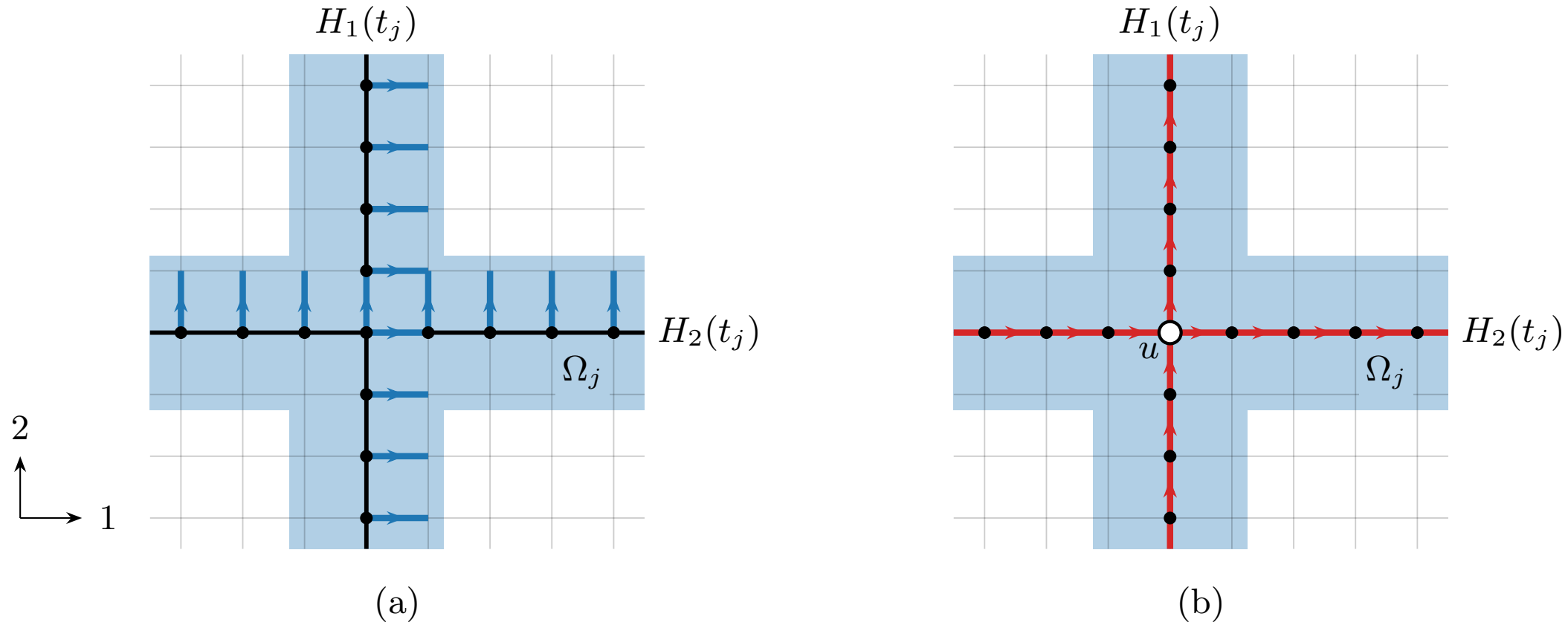
\begin{figure}[t]
\centering
\begin{tikzpicture}[x=0.55cm,y=0.55cm,
  every node/.style={font=\small},
  act/.style={line width=1.6pt,postaction={decorate},
    decoration={markings,mark=at position 0.62 with {\arrow{Stealth[length=4.5pt]}}}}]
  \foreach \off/\panel in {0/a,13/b}{
    \begin{scope}[shift={(\off,0)}]
      \path[solid strip] (-0.5,1.75) rectangle (7.5,4.25);
      \path[solid strip] (1.75,-0.5) rectangle (4.25,7.5);
      \foreach \i in {0,...,7}{\draw[lattice grid] (\i,-0.5) -- (\i,7.5); \draw[lattice grid] (-0.5,\i) -- (7.5,\i);}
      \node[anchor=south] at (3,7.5) {$H_1(t_j)$};
      \node[anchor=west] at (7.5,3) {$H_2(t_j)$};
      \node[inner sep=1.5pt,fill=StripBlue] at (6.5,2.35) {$\Omega_j$};
      \node at (3.5,-1.4) {(\panel)};
    \end{scope}}
  \begin{scope}
    \draw[support line] (3,-0.5) -- (3,7.5) (-0.5,3) -- (7.5,3);
    \foreach \i in {0,...,7}{
      \draw[act,MplBlue] (3,\i) -- (4,\i);
      \draw[act,MplBlue] (\i,3) -- (\i,4);}
    \foreach \i in {0,...,7}{\fill (3,\i) circle (1.6pt); \fill (\i,3) circle (1.6pt);}
  \end{scope}
  \begin{scope}[shift={(13,0)}]
    \foreach \i in {0,...,6}{
      \draw[act,MplRed] (\i,3) -- (\i+1,3);
      \draw[act,MplRed] (3,\i) -- (3,\i+1);}
    \draw[MplRed,line width=1.6pt] (-0.5,3) -- (0,3) (7,3) -- (7.5,3) (3,-0.5) -- (3,0) (3,7) -- (3,7.5);
    \foreach \i in {0,...,7}{\fill (3,\i) circle (1.6pt); \fill (\i,3) circle (1.6pt);}
    \draw[fill=white,line width=0.8pt] (3,3) circle (2.8pt);
    \node[anchor=north east,inner sep=2.5pt] at (3,3) {$u$};
  \end{scope}
  \draw[-{Stealth[length=4pt]},line width=0.4pt] (-2.6,0) -- (-1.6,0) node[right=1pt] {$1$};
  \draw[-{Stealth[length=4pt]},line width=0.4pt] (-2.6,0) -- (-2.6,1) node[above=1pt] {$2$};
\end{tikzpicture}
\caption{Supports of the transversal logical operators in the proof of \thrm{gauge} for $D=2$. (a) The membranes $M_1^c(t_j)$ and $M_2^c(t_j)$ act on the edges that start at the vertices (dots) of the hyperplanes $H_1(t_j)$ and $H_2(t_j)$. (b) The strings $W_1^\chi(u)$ and $W_2^\chi(u)$ through the vertex $u=(t_j,t_j)$ act on the edges along $H_2(t_j)$ and $H_1(t_j)$. The shaded region is the neighborhood $\Omega_j$ of these hyperplanes.}
\label{fig:hyperplane-support}
\end{figure}

\textit{Condition (a).}
We show that the intersection $\Omega_1\cap\dots\cap\Omega_D$ is a union of separated boxes.
Inserting the definition of $\Omega_j$ and \cref{eq:gauge-slab}, we obtain
\begin{equation}
 \Omega_1\cap\dots\cap\Omega_D
 =\bigcap_{i=1}^D\,\bigcup_{\sigma=1}^D\{v\in\Lambda\mid v_\sigma\in K_i\}
 =\bigcup_{\sigma_1,\dots,\sigma_D=1}^D\,\bigcap_{i=1}^D\{v\in\Lambda\mid v_{\sigma_i}\in K_i\}.
 \label{eq:gauge-exchange}
\end{equation}
The second equality exchanges the intersection and the union.
A vertex $v$ belongs to the middle expression if and only if, for each $i$, there is a direction $\sigma_i$ with $v_{\sigma_i}\in K_i$.
The right-hand side collects these vertices according to the directions $\sigma_1,\dots,\sigma_D$.

Furthermore, most terms of this union are empty.
We write $\sigma(i)$ for $\sigma_i$ and regard $\sigma$ as a map from $\{1,\dots,D\}$ to itself.
If two of the directions agree, $\sigma(i)=\sigma(i')$ with $i\neq i'$, the term requires a coordinate of $v$ in $K_i\cap K_{i'}$ and is empty, since the intervals do not overlap.
The remaining maps $\sigma$ are the permutations of $\{1,\dots,D\}$, and \cref{eq:gauge-exchange} becomes
\begin{equation}
 \Omega_1\cap\dots\cap\Omega_D
 =\bigcup_\sigma\{v\in\Lambda\mid v_{\sigma(i)}\in K_i\ \text{for all $i$}\}
 =\bigcup_\sigma\,\prod_{i=1}^DK_{\sigma^{-1}(i)}
 =\bigcup_\sigma\,\prod_{i=1}^DK_{\sigma(i)},
\end{equation}
where the unions are over all permutations $\sigma$.
The second equality writes the set as a product of intervals, since the coordinate in direction $\sigma(i)$ lies in $K_i$.
The third equality relabels the union by $\sigma\mapsto\sigma^{-1}$.
The intersection is thus the union of the boxes $Q_\sigma\coloneqq\prod_{i=1}^DK_{\sigma(i)}$.
For $D=2$, these are the two hatched boxes $K_1\times K_2$ and $K_2\times K_1$ of Fig.~\ref{fig:slabs}.

The boxes $Q_\sigma$ are the boxes of \lemm{interval-boxes} for the maps $f=\sigma$ and are therefore separated.
Their union $\Omega_1\cap\dots\cap\Omega_D$ is correctable by \lemm{correctable}.

\textit{Condition (b).}
We show that every element of $\mR_G$ has a transversal implementation supported on $H(t_j)$ for each $1\le j\le D$.

By \lemm{movable}(a) and (b), the membranes and the strings are code-preserving, and their logical actions, which generate $\mR_G$, do not depend on their positions.
We can therefore place the membranes at the position $t_j$ chosen above and the strings through the vertex $u=(t_j,\dots,t_j)$.
By \cref{eq:gauge-supports}, the membrane $M_i^c(t_j)$ is supported on the hyperplane $H_i(t_j)$.
The string $W_i^\chi(u)$ is supported on the line $\{u+x\hat\imath\in\Lambda\mid x\in\mbZ_L\}$.
A vertex $v=u+x\hat\imath$ of this line differs from $u=(t_j,\dots,t_j)$ only in the coordinate $v_i$.
It therefore satisfies $v_k=t_j$ for another direction $k\neq i$, so that the line lies in the hyperplane $H_k(t_j)$.
Both are thus supported on $H(t_j)$ (Fig.~\ref{fig:hyperplane-support}), and so are their products and inverses.

For such an implementation $P$, \lemm{nbhd}(a) gives
\begin{equation}
 N_{2^{j-1}s}(\supp P)\subseteq N_{2^{j-1}s}\bigl(H(t_j)\bigr)=\Omega_j.
\end{equation}

The sets $\Omega_1,\dots,\Omega_D$ thus form a cleaning sequence of length $D$ and spread $s$ for $\mR_G$, and \corr{partition} gives $\overline U\in\mC_D(\mR_G)$.
\end{proof}

Note that this construction does not use the periodicity of the lattice.
It also applies to quantum double models with boundaries, as in Sec.~\ref{sec:boundary}, when the boxes lie in the interior of the lattice.

\subsection{Example of an excluded logical gate}

We now use \thrm{gauge} to exclude a logical gate.
For $D=2$ and the groups $D_4$ and $Q_8$, we show that the gate $I-2\ketbra{\psi_0}{\psi_0}$ of the main text does not belong to $\mC_2(\mR_G)$.

We define the dihedral group $D_4$ and the quaternion group $Q_8$ by the presentations
\begin{align}
 D_4&=\langle r,s\mid r^4=1,\ s^2=1,\ srs^{-1}=r^{-1}\rangle,\label{eq:dihedral}\\
 Q_8&=\langle r,s\mid r^4=1,\ s^2=r^2,\ srs^{-1}=r^{-1}\rangle.
\end{align}
In either group, the center is $Z(G)=\{1,z\}$ with $z\coloneqq r^2$.

Let $\mathbf 1$ be the configuration with the identity on every edge.
As in the main text, we write $\ket{\psi_0}\coloneqq\ket{[\mathbf 1]}$ for the basis state of its orbit.

\begin{scor}[Excluded gate]
\label{corr:gauge-diag}
Let $D=2$, and let $G$ be $D_4$ or $Q_8$.
Then the following hold.
\begin{enumerate}[\upshape (a)]
\item The gate $I-2\ketbra{\psi_0}{\psi_0}$ does not belong to $\mC_2(\mR_G)$.
\item If $L\ge6s+6$, this gate cannot be the logical action of a code-preserving unitary with spread at most $s$.
\end{enumerate}
\end{scor}

\begin{proof}
(a) We write $V\coloneqq I-2\ketbra{\psi_0}{\psi_0}$ for this gate.
By \lemm{movable}(c), the logical actions $\mu_1^z$ and $\mu_2^z$ of the membranes of $z$ in the two directions permute the basis states $\ket{[\mathbf g]}$ and commute with each other.
With $V^\dagger=V$, we obtain
\begin{equation}
 \gc{\gc V{\mu_1^z}}{\mu_2^z}
 =V\,\bigl(\mu_1^zV\mu_1^{z\dagger}\bigr)\,\bigl(\mu_2^zV\mu_2^{z\dagger}\bigr)\,\bigl(\mu_1^z\mu_2^zV\mu_2^{z\dagger}\mu_1^{z\dagger}\bigr).
 \label{eq:gauge-excluded}
\end{equation}
The first factor $V$ changes the sign of the basis state $\ket{\psi_0}$ and leaves the other basis states unchanged.
The other three factors do the same for the basis states $\mu_1^z\ket{\psi_0}$, $\mu_2^z\ket{\psi_0}$, and $\mu_1^z\mu_2^z\ket{\psi_0}$.

We next show that this commutator has the eigenvalues $-1$ and $+1$.
We define the holonomy $w_i(\mathbf g)$ of a configuration $\mathbf g$ in direction $i$ ($i=1,2$) as the product of its components along the closed path from the origin $0\in\Lambda$ in this direction,
\begin{equation}
 w_i(\mathbf g)\coloneqq g_{e_{0,i}}\,g_{e_{\hat\imath,i}}\,g_{e_{2\hat\imath,i}}\cdots g_{e_{(L-1)\hat\imath,i}}.
\end{equation}
A gauge transformation $A_{\mathbf h}$ maps each component $g_{e_{v,i}}$ to $h_v\,g_{e_{v,i}}\,h_{v+\hat\imath}^{-1}$, so that
\begin{equation}
 w_i(\mathbf h\cdot\mathbf g)=h_0\,w_i(\mathbf g)\,h_0^{-1}.
\end{equation}

The configuration $\mathbf 1$ has $(w_1,w_2)=(1,1)$.
The membrane $M_i^z(0)$ multiplies one component of the holonomy $w_i$ by $z$ and leaves the other holonomy unchanged.
The basis states $\mu_1^z\ket{\psi_0}$, $\mu_2^z\ket{\psi_0}$, and $\mu_1^z\mu_2^z\ket{\psi_0}$ therefore have $(w_1,w_2)=(z,1)$, $(1,z)$, and $(z,z)$.
Since $z$ is central, these holonomies are unchanged by gauge transformations.
The three configurations are therefore outside the orbit of $\mathbf 1$, and their basis states are orthogonal to $\ket{\psi_0}$,
\begin{equation}
 \braket{\psi_0|\mu_1^z|\psi_0}
 =\braket{\psi_0|\mu_2^z|\psi_0}
 =\braket{\psi_0|\mu_1^z\mu_2^z|\psi_0}=0.
 \label{eq:gauge-expectation}
\end{equation}

The second factor of \cref{eq:gauge-excluded} therefore leaves $\ket{\psi_0}$ unchanged,
\begin{equation}
 \mu_1^zV\mu_1^{z\dagger}\ket{\psi_0}
 =\ket{\psi_0}-2\,\mu_1^z\ket{\psi_0}\braket{\psi_0|\mu_1^{z\dagger}|\psi_0}
 =\ket{\psi_0},
\end{equation}
and so do the third and the fourth factors.
We thus obtain the eigenvalue $-1$,
\begin{equation}
 \gc{\gc V{\mu_1^z}}{\mu_2^z}\ket{\psi_0}=V\ket{\psi_0}=-\ket{\psi_0}.
\end{equation}

Let $\mathbf g'$ be the flat configuration that has $r$ on the edges $e_{v,1}$ with $v_1=0$ and $1$ on all other edges.
It has the holonomy $w_1(\mathbf g')=r$, which is conjugate to neither $1$ nor $z$.
The basis state $\ket{[\mathbf g']}$ therefore differs from the four basis states above and is orthogonal to them.
All four factors of \cref{eq:gauge-excluded} then leave it unchanged, and we obtain the eigenvalue $+1$,
\begin{equation}
 \gc{\gc V{\mu_1^z}}{\mu_2^z}\ket{[\mathbf g']}=\ket{[\mathbf g']}.
\end{equation}
The commutator is therefore not a scalar.
Since $\mu_1^z$ and $\mu_2^z$ belong to $\mR_G$, the gate $V$ does not belong to $\mC_2(\mR_G)$.

(b) For $D=2$, the condition of \thrm{gauge} is $L\ge6s+6$.
The theorem then gives $\overline U\in\mC_2(\mR_G)$ for every code-preserving unitary $U$ with spread at most $s$.
By (a), we obtain $\overline U\neq V$.
\end{proof}

\section{Quantum double model of \texorpdfstring{$D_4^{k-1}\times\mbZ_2$}{D4\textasciicircum(k-1) x Z2} with boundaries}
\label{sec:boundary}

In this section, we consider the quantum double model of $D_4^{k-1}\times\mbZ_2$ with $k\ge2$ on a square lattice with boundary conditions on its four sides~\cite{WarmanSchaferNameki2026}.
This code admits transversal implementations of the logical $Z$ gates and the multi-controlled $Z$ gate, all of which are diagonal in the computational basis.
We ask whether a logical Hadamard gate, which maps a computational basis state to a superposition, can also be implemented by a local circuit of depth independent of the lattice size.
Here and in Sec.~\ref{sec:gsc}, we choose the supports of the transversal gates and apply \corr{scalar} with $m=2$ to derive commutation relations between logical operators.

Let $U$ be a code-preserving unitary of spread at most $s$, and let $P_1,P_2$ be code-preserving transversal unitaries with commuting logical actions $\overline{P_1}$ and $\overline{P_2}$.
With $A=\overline U\overline{P_1}\overline U^\dagger$, the relation $\overline{P_1}^\dagger\overline{P_2}\overline{P_1}=\overline{P_2}$ gives
\begin{equation}
 \gc{\gc{\overline U}{\overline{P_1}}}{\overline{P_2}}=(A\overline{P_1}^\dagger)\overline{P_2}(\overline{P_1} A^\dagger)\overline{P_2}^\dagger
 =A\overline{P_2} A^\dagger\overline{P_2}^\dagger=\gc{A}{\overline{P_2}}.
 \label{eq:commuting-pair}
\end{equation}
For $S_1,S_2$ in \cref{eq:regions}, \corr{scalar}(a) implies that $\gc{A}{\overline{P_2}}$ is a scalar if $S_2$ is correctable. By \corr{scalar}(b), it equals $I$ if $S_1\cap\supp P_2=\emptyset$.

\subsection{Boundary conditions and the logical computational basis}
\label{sec:rect}

In this subsection, we derive the logical computational basis from the boundary conditions on the four sides.
The paths used for transversal gates in Sec.~\ref{sec:gauge} wind around the torus. Here they connect two boundary vertices.
We use the gauge transformations allowed at the endpoints to classify flat configurations into gauge orbits.

Here and in Sec.~\ref{sec:gsc}, each edge of the square lattice $\{0,\dots,L\}^2$ with $L\ge2$ is a site with Hilbert space $\mbC[G]$ for a finite group $G$.
The distance between two edges is the larger of the horizontal and vertical distances between their midpoints.
Vertices on the perimeter are boundary vertices. All others are interior vertices.
We orient horizontal edges to the right and vertical edges upward.
The proof of \lemm{box} uses only edges and plaquettes inside the box, so it applies to the entire square.
Let $P_v$ denote the product along a path from the lower left corner $o=(0,0)$ to $v$ that takes only rightward or upward steps. The lemma gives a one-to-one correspondence between flat configurations and vertex assignments satisfying
\begin{equation}
 P_o=1,\qquad g_e=P_u^{-1}P_v\qquad(e\colon u\to v).
 \label{eq:rect-path}
\end{equation}
Since $g_e^{-1}=P_v^{-1}P_u$ on a reversed edge, the intermediate factors cancel along any path from $u$ to $v$, leaving $P_u^{-1}P_v$.
In both codes, the allowed gauge transformations $h_v\in H_v\le G$ are independent at each vertex, with $H_o=\{1\}$, and preserve the boundary conditions.
The code space consists of the invariant superpositions of flat configurations satisfying these conditions.
As in \lemm{gauge-basis}, each gauge orbit corresponds to one logical basis state, so we classify the orbits.

\begin{slem}[Gauge orbits on the square lattice]
\label{lemm:rect-orbits}
Two flat configurations that satisfy the boundary conditions belong to the same orbit if and only if their left cosets $P_vH_v\coloneqq\{P_vh\mid h\in H_v\}$ agree at every vertex.
\end{slem}
\begin{proof}
By \cref{eq:rect-path},
\begin{equation}
 g_e\longmapsto h_u g_e h_v^{-1}
 =(P_u h_u^{-1})^{-1}(P_v h_v^{-1}),
 \label{eq:rect-gauge}
\end{equation}
so the transformed values $P_vh_v^{-1}$ range independently over the cosets $P_vH_v$.
\end{proof}

For $1\le j<k$, let $r_j,s_j$ denote the generators $r,s$ of \cref{eq:dihedral} in the $j$th $D_4$ factor of $G=D_4^{k-1}\times\mbZ_2$. Let $s_k$ generate the last $\mbZ_2$ factor.
Since $s_jr_js_j=r_j^{-1}$, we have $(s_jr_j)^2=1$ and $s_jr_j^2s_j=r_j^{-2}=r_j^2$. Elements of different factors commute.
We use the following boundary conditions.

\begin{sdefinition}[$D_4^{k-1}\times\mbZ_2$ code on the square lattice]
\label{deff:wsn-code}
Assign the following subgroups to the left, right, bottom, and top sides, respectively.
\begin{equation}
 \begin{aligned}
 K_{\mathrm L}=K_{\mathrm R}&=\langle s_jr_j\mid 1\le j<k\rangle,\qquad
 K_{\mathrm B}=\langle s_1,\dots,s_k\rangle,\\
 K_{\mathrm T}&=\langle s_1,\,r_j^2s_{j+1}\mid 1\le j<k\rangle .
 \end{aligned}
 \label{eq:wsn-sides}
\end{equation}
Each boundary edge takes values in the subgroup of its side.
Set $H_v=G$ in the interior, $H_v=\{1\}$ at the corners, and $H_v$ equal to the side subgroup at all other boundary vertices.
\end{sdefinition}
Both endpoint transformations of a boundary edge belong to its side subgroup, so they preserve the boundary condition.

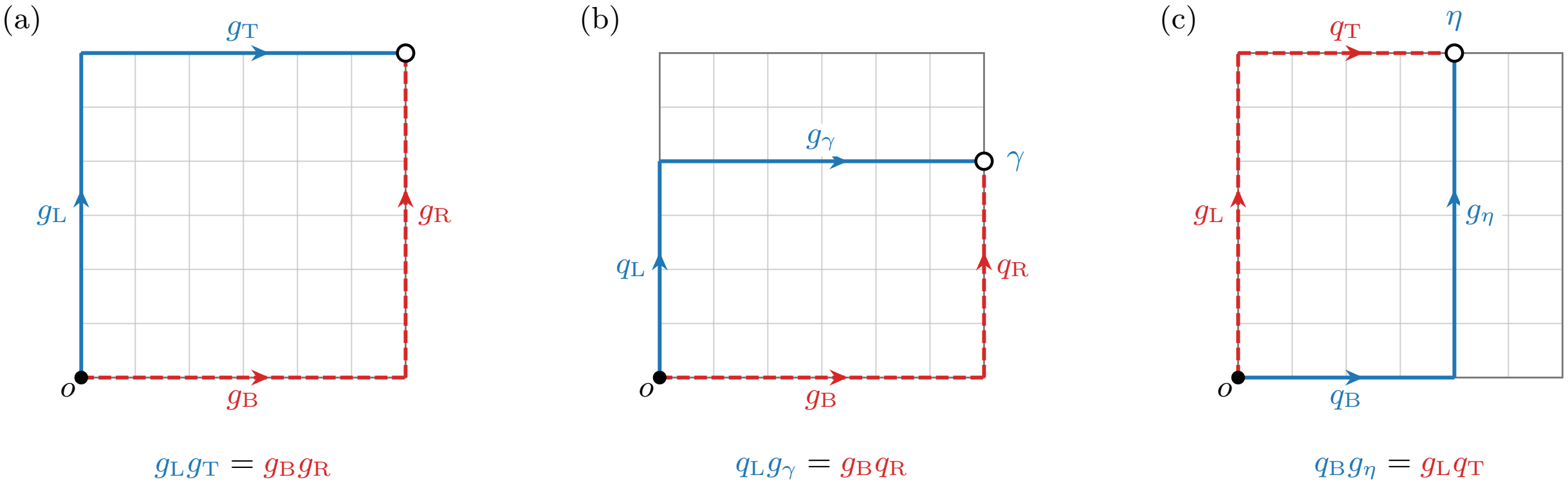
\begin{figure*}[t]
\centering
\begin{tikzpicture}[x=.031\textwidth,y=.031\textwidth,font=\small,
  along/.style={line width=1.12pt,postaction={decorate},
    decoration={markings,mark=at position .58 with {\arrow{Stealth[length=5.3pt,width=4.6pt]}}}},
  first/.style={along,draw=MplBlue,text=MplBlue},
  second/.style={along,draw=MplRed,text=MplRed,dash pattern=on 3.7pt off 1.35pt},
  lab/.style={fill=white,inner sep=1.7pt},endpt/.style={circle,draw=black,fill=white,inner sep=0pt,minimum size=4.8pt,line width=.85pt}]
\foreach \off/\panel in {0/a,10.7/b,21.4/c}{
  \begin{scope}[shift={(\off,0)}]
   \node at (-1.10,6.60) {(\panel)};
   \draw[step=1,lattice grid] (0,0) grid (6,6);
   \draw[black!55,line width=.5pt] (0,0) rectangle (6,6);
   \node[below left,inner sep=1.5pt] at (0,0) {$o$};
  \end{scope}
}
\begin{scope}
 \draw[first] (0,0) -- node[left] {$g_{\mathrm L}$} (0,6);
 \draw[first] (0,6) -- node[above] {$g_{\mathrm T}$} (6,6);
 \draw[second] (0,0) -- node[below] {$g_{\mathrm B}$} (6,0);
 \draw[second] (6,0) -- node[right] {$g_{\mathrm R}$} (6,6);
 \node[endpt] at (6,6) {};
 \node at (3,-1.68) {$\color{MplBlue}g_{\mathrm L}g_{\mathrm T}\color{black}=\color{MplRed}g_{\mathrm B}g_{\mathrm R}$};
\end{scope}
\begin{scope}[shift={(10.7,0)}]
 \draw[first] (0,0) -- node[left] {$q_{\mathrm L}$} (0,4);
 \draw[first] (0,4) -- node[lab,above=1pt] {$g_\gamma$} (6,4) node[right=3pt] {$\gamma$};
 \draw[second] (0,0) -- node[below] {$g_{\mathrm B}$} (6,0);
 \draw[second] (6,0) -- node[right] {$q_{\mathrm R}$} (6,4);
 \node[endpt] at (6,4) {};
 \node at (3,-1.68) {$\color{MplBlue}q_{\mathrm L}g_\gamma\color{black}=\color{MplRed}g_{\mathrm B}q_{\mathrm R}$};
\end{scope}
\begin{scope}[shift={(21.4,0)}]
 \draw[first] (0,0) -- node[below] {$q_{\mathrm B}$} (4,0);
 \draw[first] (4,0) -- node[lab,right=1pt] {$g_\eta$} (4,6) node[above=3pt] {$\eta$};
 \draw[second] (0,0) -- node[left] {$g_{\mathrm L}$} (0,6);
 \draw[second] (0,6) -- node[above] {$q_{\mathrm T}$} (4,6);
 \node[endpt] at (4,6) {};
 \node at (3,-1.68) {$\color{MplBlue}q_{\mathrm B}g_\eta\color{black}=\color{MplRed}g_{\mathrm L}q_{\mathrm T}$};
\end{scope}
\foreach \off in {0,10.7,21.4}{\fill (\off,0) circle (2pt);}
\end{tikzpicture}
\caption{Two paths (solid and dashed) from $o$ (filled dot) to a common endpoint (open dot). For a flat configuration the ordered products along the arrows agree.
(a) Two paths to the upper right corner.
(b) A path along row $\gamma$ compared with one along the bottom.
(c) A path along column $\eta$ compared with one along the left side.
The products along $\gamma$ and $\eta$ are $g_\gamma$ and $g_\eta$, respectively.
The $g$ labels on the boundary denote products along entire sides and the $q$ labels denote products from the initial corner of each side to an endpoint of $\gamma$ or $\eta$.}
\label{fig:boundary-paths}
\end{figure*}

Write $g_{\mathrm L},g_{\mathrm R}$ for the products up the left and right sides and $g_{\mathrm B},g_{\mathrm T}$ for the products from left to right along the bottom and top.
Comparing the two paths in Fig.~\ref{fig:boundary-paths}(a) gives
\begin{equation}
 g_{\mathrm L}g_{\mathrm T}=P_{(L,L)}=g_{\mathrm B}g_{\mathrm R}.
 \label{eq:wsn-corners}
\end{equation}
In the interior, $P_vH_v=G$. At a noncorner vertex $v$ on a side starting at $u$, the product $P_u^{-1}P_v$ belongs to $H_v$, so $P_vH_v=P_uH_v$.
Since $H_v=\{1\}$ at the corners, \lemm{rect-orbits} identifies each orbit by its four corner values, or equivalently, since $P_o=1$, by its four side products.
To realize any such products satisfying \cref{eq:wsn-corners}, set $P_v=P_u$ at the noncorner vertices of each side and $P_v=1$ in the interior.

To label the orbits by bits, compare the parities of the exponents of $r_j$ in \cref{eq:wsn-corners}.
Each element of the $j$th $D_4$ factor has a unique form $r_j^a s_j^b$ with $0\le a<4$ and $b\in\{0,1\}$. Since $s_jr_js_j=r_j^{-1}$,
\begin{equation}
 (r_j^a s_j^b)(r_j^{a'}s_j^{b'})=r_j^{a+(-1)^b a'}s_j^{b+b'}.
\end{equation}
Thus the parities of both exponents add modulo two.
The exponent of $r_j$ is even on $K_{\mathrm B}$ and $K_{\mathrm T}$. On $K_{\mathrm L}=K_{\mathrm R}$ its parity is the exponent of $s_jr_j=r_j^{-1}s_j$.
By \cref{eq:wsn-corners}, the exponents of $s_jr_j$ on the left and right agree for every $j$. Thus for bits $a_1,\dots,a_k$ and $b_2,\dots,b_k$,
\begin{equation}
 g_{\mathrm L}=g_{\mathrm R}=\prod_{j=1}^{k-1}(s_jr_j)^{b_{j+1}},\qquad
 g_{\mathrm B}=\prod_{j=1}^k s_j^{a_j}.
\end{equation}
Since $(s_jr_j)^{-1}s_j(s_jr_j)=r_j^{-1}s_jr_j=r_j^{-2}s_j=r_j^2s_j$, we obtain
\begin{equation}
 g_{\mathrm T}=g_{\mathrm L}^{-1}g_{\mathrm B}g_{\mathrm L}
 =\prod_{j=1}^{k-1}r_j^{2a_j b_{j+1}}\prod_{j=1}^{k}s_j^{a_j}.
\end{equation}
In \cref{eq:wsn-sides}, only the generator $r_j^2s_{j+1}$ contributes to the exponents of $r_j^2$ and $s_{j+1}$ in $K_{\mathrm T}$. By uniqueness of the exponents, $g_{\mathrm T}\in K_{\mathrm T}$ if and only if these two exponents agree for every $j<k$.
Set $b_1=a_1$. Equating the exponents and iterating the resulting recurrence gives
\begin{equation}
 a_{j+1}=a_j b_{j+1}\quad(1\le j<k),\qquad
 a_j=b_1\cdots b_j\quad(1\le j\le k).
 \label{eq:wsn-prefix}
\end{equation}
Thus the bit strings $b\in\{0,1\}^k$ label the orbits $O_b$ bijectively.
As in \lemm{gauge-basis}, we encode $k$ qubits by
\begin{equation}
 J\ket{b}=\frac{1}{\sqrt{\abs{O_b}}}\sum_{\mathbf g\in O_b}\ket{\mathbf g}.
 \label{eq:wsn-encoding}
\end{equation}

\subsection{Transversal gates and erasure correction}
\label{sec:wsn-transversal}

To apply \corr{scalar}, we study the supports of the transversal implementations of the logical $Z$ gates and the multi-controlled $Z$ gate~\cite{WarmanSchaferNameki2026}.
We first compute how the phase that single-edge diagonal unitaries give to each logical basis state depends on the choice of row or column.
We then derive a sufficient condition for correcting erasures where the neighborhoods of two supports overlap.

Along a row, we apply one of the following two gates to every edge. The first acts on the first factor and the second on the last factor.
\begin{equation}
 \ket{r_1^a s_1^b}\longmapsto(-1)^{a+b}\ket{r_1^a s_1^b},\qquad
 \ket{s_k^b}\longmapsto(-1)^b\ket{s_k^b}.
\end{equation}
Along a column, we apply the following gate to the $j$th factor of every edge.
\begin{equation}
 \ket{r_j^a s_j^b}\longmapsto(-1)^a\ket{r_j^a s_j^b}
 \qquad(1\le j<k).
 \label{eq:wsn-strings}
\end{equation}
Each gate acts trivially on the other factors. Since the exponents add modulo two, the product of the phases along a path equals the phase evaluated on the ordered product of its edge values.

Let $g_\gamma$ and $g_\eta$ be the ordered products along any row $\gamma$ from left to right and any column $\eta$ from bottom to top, respectively.
Write $q_{\mathrm L},q_{\mathrm R},q_{\mathrm B},q_{\mathrm T}$ for the products along each side from its initial corner to the corresponding path endpoint. Comparing the solid and dashed paths in Fig.~\ref{fig:boundary-paths}(b) and (c) gives
\begin{equation}
 q_{\mathrm L}g_{\gamma}=g_{\mathrm B}q_{\mathrm R},\qquad
 q_{\mathrm B}g_{\eta}=g_{\mathrm L}q_{\mathrm T}.
\end{equation}
In $q_{\mathrm L}$ and $q_{\mathrm R}$, the exponents of $r_1$ and $s_1$ sum to an even number because $s_1r_1=r_1^{-1}s_1$, and $s_k$ is absent.
Thus the two gates along $\gamma$ give the same phases as along the bottom, namely $(-1)^{a_1}=(-1)^{b_1}$ and $(-1)^{a_k}=(-1)^{b_1\cdots b_k}$, respectively, by \cref{eq:wsn-prefix}.
In $q_{\mathrm B}$ and $q_{\mathrm T}$, the exponent of $r_j$ is even. Thus the gate on the $j$th factor along $\eta$ gives the same phase $(-1)^{b_{j+1}}$ as along the left side.

These phases are the same for every configuration in \cref{eq:wsn-encoding}.
Hence any row supports transversal implementations of the logical Pauli $Z_1$ and the multi-controlled $Z$ gate $C^{k-1}Z=I-2\ketbra{1\cdots1}{1\cdots1}$, and any column supports a transversal implementation of $Z_{j+1}$ for each $1\le j<k$.

\begin{figure*}[!t]
\centering
\begin{tikzpicture}[x=.031\textwidth,y=.031\textwidth,every node/.style={font=\small},
  rim/.style={black!70,line width=.65pt},
  measure/.style={{Bar[width=3pt]}-{Bar[width=3pt]},line width=.45pt}]
  \node at (-1,7.75) {(a)};
  \draw[lattice grid,step=1] (0,0) grid (7,7);
  \draw[rim] (0,0) rectangle (7,7);
  \draw[MplBlue,line width=.85pt,step=1] (1,1) grid (6,6);
  \foreach \j in {1,...,6}{
    \foreach \i in {1,...,6}{\fill[MplBlue] (\i,\j) circle (1.35pt);}
    \foreach \i in {0,7}{\draw[fill=white] (\i,\j) circle (1.35pt) (\j,\i) circle (1.35pt);}
  }
  \foreach \i in {0,7}{\foreach \j in {0,7}{\draw[fill=white] (\i,\j) circle (1.35pt);}}
  \node[fill=white,inner sep=1.5pt] at (3.5,3.5) {$E$};
  \begin{scope}[shift={(10.8,0)}]
    \node at (-1,7.75) {(b)};
    \path[solid strip] (0,0) rectangle (7,2);
    \draw[lattice grid,step=1] (0,0) grid (7,7);
    \draw[rim] (0,0) rectangle (7,7);
    \draw[support line] (0,1) -- (7,1) node[right] {$\gamma_1$};
    \draw[support line] (0,6) -- (7,6) node[right] {$\gamma_2$};
    \draw[measure] (-.52,1) -- node[left] {$s$} (-.52,2);
    \draw[measure] (3.5,1) -- node[fill=white,inner sep=2pt] {$L-2$} (3.5,6);
  \end{scope}
  \begin{scope}[shift={(21.6,0)}]
    \node at (-1,7.75) {(c)};
    \path[solid strip] (2,0) rectangle (4,7);
    \path[hatched strip] (0,1) rectangle (7,5);
    \path[overlap] (2,1) rectangle (4,5);
    \draw[lattice grid,step=1] (0,0) grid (7,7);
    \draw[rim] (0,0) rectangle (7,7);
    \draw[support line] (3,0) -- (3,7) node[above] {$\gamma_1$};
    \draw[support line] (0,3) -- (7,3) node[right] {$\gamma_2$};
    \draw[black,line width=.65pt] (2,1) rectangle (4,5);
    \foreach \i in {2.5,3.5}{\foreach \j in {1,...,5}
      {\fill[black] (\i,\j) circle (1.55pt);}}
    \foreach \i in {2,3,4}{\foreach \j in {1.5,2.5,3.5,4.5}
      {\fill[black] (\i,\j) circle (1.55pt);}}
    \draw[measure] (-.55,1) -- node[left] {$2s$} (-.55,3);
    \draw[measure] (-.55,3) -- node[left] {$2s$} (-.55,5);
    \draw[measure] (2,-.53) -- node[left,pos=0] {$s$} (3,-.53);
    \draw[measure] (3,-.53) -- node[right,pos=1] {$s$} (4,-.53);
  \end{scope}
\end{tikzpicture}
\caption{Erasure of edges in the lattice interior and an upper bound on the support of the twofold commutator for $L=7$ and $s=1$.
(a) Open circles mark boundary vertices. The blue edges form the set $E$ of edges joining two interior vertices.
(b) For parallel paths, the $s$-neighborhood of $\gamma_1$ (shaded) misses $\gamma_2$.
(c) For perpendicular paths, the $s$-neighborhood of $\gamma_1$ overlaps the $2s$-neighborhood of $\gamma_2$ (hatched). Black dots mark the midpoints of edges in the overlap. All these edges belong to $E$.}
\label{fig:boundary}
\end{figure*}
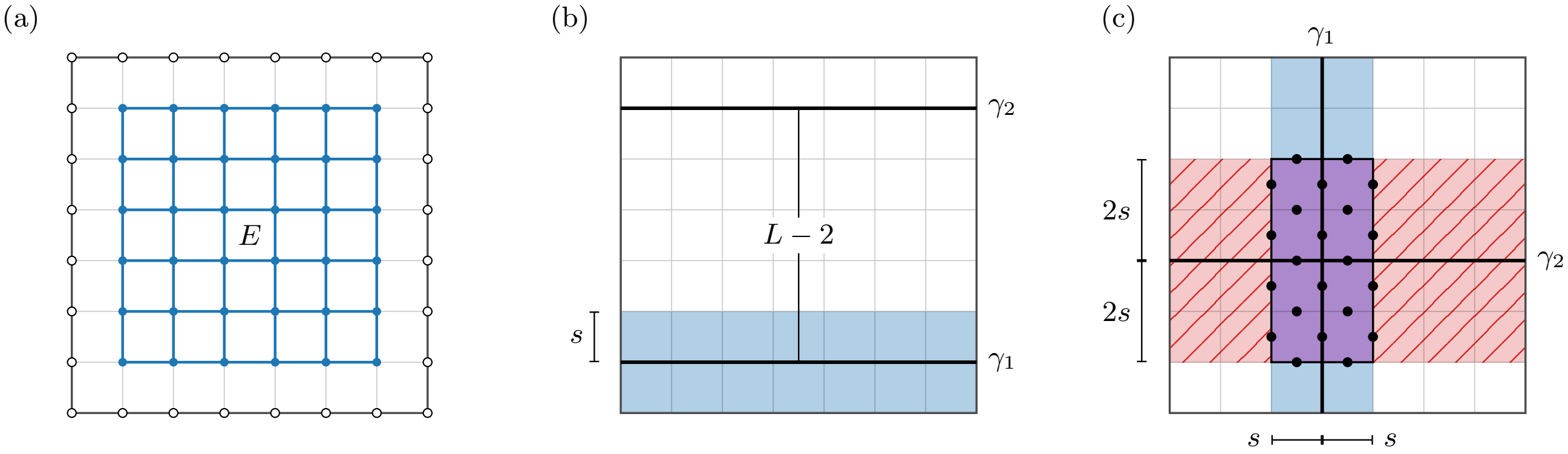

To apply \corr{scalar}(a) to the overlap of the neighborhoods of a row and a column, we study erasure of edges in the lattice interior [Fig.~\ref{fig:boundary}(a)].

\begin{slem}[Erasure of edges in the lattice interior]
\label{lemm:rect}
The set $E$ of all edges joining two interior vertices is correctable.
\end{slem}
\begin{proof}
For each boundary vertex $u$, fix a path from $o$ to $u$ along the perimeter. By \cref{eq:rect-path}, the product along this path is $P_u$.
Using the perimeter edges as controls, we permute the basis of each edge $e$ joining $u$ to an interior vertex $v$ according to its orientation.
\begin{equation}
 \begin{aligned}
 g_e&\longmapsto P_u g_e=P_v &&(u\to v),\\
 g_e&\longmapsto g_e P_u^{-1}=P_v^{-1} &&(v\to u).
 \end{aligned}
\end{equation}
This unitary $V$ acts only outside $E$.

For fixed perimeter edge values, the interior $P_v$ range independently over $G$. By \cref{eq:rect-gauge}, interior gauge transformations relate any two such assignments, so they have equal amplitudes in every code state.
After $V$, the configuration off the perimeter depends only on the interior $P_v$. The uniform superposition $\ket{\chi}$ of these configurations is therefore independent of the perimeter values.
Thus for every code state $\ket{\psi}$,
\begin{equation}
 V\ket{\psi}=\ket{\psi_{\partial}}\otimes\ket{\chi},
\end{equation}
where $\ket{\psi_{\partial}}$ is the state on the perimeter.
Since $V$ commutes with erasure of $E$, we can apply $V$ after erasure, reprepare all edges off the perimeter in $\ket{\chi}$, and apply $V^\dagger$ to recover $\ket{\psi}$.
\end{proof}

\subsection{Circuit depth of the logical Hadamard gate}
\label{sec:wsn}

In this subsection, we examine how the logical action $\overline U$ of a code-preserving unitary $U$ transforms the computational basis.
Since the computational basis is the joint eigenbasis of $Z_1,\dots,Z_k$, we first derive the commutation relations between $A_j\coloneqq\overline UZ_j\overline U^\dagger$ and the logical gates implemented transversally in the preceding subsection.

\begin{sthm}[Permutations of the logical computational basis]
\label{thrm:wsn}
Let $U$ be a unitary of spread at most $s$ preserving the code of Definition~\ref{deff:wsn-code}.
If $L>4s+2$, then there are a permutation $\pi$ of $\{0,1\}^k$ and phases $\theta_b$ such that
\begin{equation}
 \overline U\ket{b}=e^{\mathrm i\theta_b}\ket{\pi(b)}\qquad(b\in\{0,1\}^k).
\end{equation}
\end{sthm}
\begin{proof}
For each $i,j$, use the transversal gates in Sec.~\ref{sec:wsn-transversal} to choose an implementation $P_1$ of $Z_j$ and an implementation $P_2$ of $Z_i$ or $C^{k-1}Z$.
Let $\gamma_1,\gamma_2$ be their respective paths.
Since $Z_j$ commutes with both $Z_i$ and $C^{k-1}Z$, the twofold commutator in \cref{eq:commuting-pair} equals $\gc{A_j}{Z_i}$ or $\gc{A_j}{C^{k-1}Z}$, respectively.

For parallel paths, use rows or columns $1$ and $L-1$ [Fig.~\ref{fig:boundary}(b)].
Since their separation is $L-2>s$, the neighborhood $N_{s}(\gamma_1)$ is disjoint from $\gamma_2$.
The commutator therefore equals $I$ by \corr{scalar}(b).

For perpendicular paths, take both the row and column indices to be $c=\lfloor L/2\rfloor$ [Fig.~\ref{fig:boundary}(c)].
By \cref{eq:regions}, $S_2\subseteq N_{s}(\gamma_1)\cap N_{2s}(\gamma_2)$.
By the definition of the distance, both coordinates of the midpoint of every edge in $S_2$ differ from $c$ by at most $2s$.
At either endpoint the difference increases by at most $\tfrac12$.
Since
\begin{equation}
 2s+\tfrac12<\frac{L-1}{2}\le c\le L-c,
\end{equation}
both coordinates of each endpoint lie strictly between $0$ and $L$.
Thus $S_2$ is a subset of the correctable set $E$ of \lemm{rect}, and \corr{scalar}(a) gives a scalar commutator.

Thus $A_j C^{k-1}Z A_j^\dagger=\lambda C^{k-1}Z$ and $A_j Z_i A_j^\dagger=\mu Z_i$ for phases $\lambda,\mu$.
Since $C^{k-1}Z$ changes only the sign of $\ket{1\cdots1}$,
\begin{equation}
 \tr(C^{k-1}Z)=2^k-2,\qquad
 \tr(C^{k-1}Z\,Z_i)=\tr(Z_i)-2\mel{1\cdots1}{Z_i}{1\cdots1}=2.
\end{equation}
Both traces are nonzero for $k\ge2$. Conjugation by $A_j$ preserves them, so $\lambda=\lambda\mu=1$.
Hence $\mu=1$ and every $Z_i$ commutes with every $A_j$.

The joint eigenspace of the $Z_j$ with eigenvalues $(-1)^{b_j}$ is spanned by $\ket{b}$.
Since $A_j=\overline U Z_j\overline U^\dagger$, the corresponding joint eigenspace of the $A_j$ is spanned by $\overline U\ket{b}$.
Each $Z_i$ preserves this one-dimensional space, so $\overline U\ket{b}$ is a joint eigenvector of all $Z_i$ and hence a computational basis state up to a phase.
Unitarity preserves orthogonality, so distinct inputs give distinct basis states and $\pi$ is a permutation.
\end{proof}

By \thrm{wsn}, any logical gate that maps a computational basis state to a superposition of two or more such states requires spread at least $(L-2)/4$. This applies in particular to a logical Hadamard gate.
If each gate has support of diameter at most $r>0$, each layer has spread at most $r$. By \lemm{spread}(c), a depth-$h$ circuit has spread at most $hr$, so
\begin{equation}
 h\ge\frac{L-2}{4r}.
\end{equation}

\section{Coset surface code for the Toffoli gate}
\label{sec:gsc}

In this section, we use the coset surface code and transversal gates of Manjunath et al.~\cite{manjunath2026universalquantumcomputationgroup} to study how exchanging the control and target of a logical CNOT gate affects its circuit depth.
Conjugation by a CNOT gate leaves $X$ on the target unchanged and maps $X$ on the control to the product of $X$ on both qubits.
We therefore examine $X_3$, which has a transversal implementation on the right boundary.
For $i=1,2$, we give a depth-one implementation of $\mathrm{CX}_{i3}$ with target $3$ and use \corr{scalar}(b) to derive a linear depth bound for $\mathrm{CX}_{3i}$ with control $3$.

\subsection{Transversal gates on opposite boundaries}

In this subsection, we derive implementations of $\mathrm{CX}_{i3}$ from the left-boundary construction for the logical Toffoli gate $\mathrm{CCX}_{123}$.
To apply \corr{scalar}(b) to $\mathrm{CX}_{3i}$, we implement $X_3$ on the right boundary and determine the distance between the two supports.

Here $X_i$ denotes Pauli $X$ on qubit $i$.
Let $G\coloneqq\langle X_1,X_2,X_3,\mathrm{CCX}_{123}\rangle$ act on the computational basis of three qubits, and set $K\coloneqq\{g\in G\mid g\ket{000}=\ket{000}\}$.

Using subgroup boundary conditions~\cite{Beigi_2011}, we fix the vertical edges on the left to $1$ and restrict those on the right to $K$.
Set $H_v=\{1\}$ on the left, $H_v=K$ on the right, and $H_v=G$ elsewhere.

Let $g$ be the value of $P_v$ in \cref{eq:rect-path} at the lower right corner.
The boundary conditions give $P_v=1$ on the left and $P_vK=gK$ on the right [Fig.~\ref{fig:csc-actions}(a)].
Every coset occurs by taking $P_v=g$ on the right and $P_v=1$ elsewhere.
By \lemm{rect-orbits}, each $gK$ labels one orbit.
As in \lemm{gauge-basis}, we write $\ket{gK}_L$ for the normalized uniform superposition over this orbit.
The subscript $L$ denotes an encoded state.

Products of $X_1,X_2,X_3$ map $\ket{000}$ to every computational basis state, and
\begin{equation}
 g\ket{000}=g'\ket{000}\quad\Longleftrightarrow\quad (g')^{-1}g\in K
 \quad\Longleftrightarrow\quad gK=g'K.
\end{equation}
Hence $Jg\ket{000}\coloneqq\ket{gK}_L$ defines an encoding of three qubits.

Let $\mE_{\mathrm{L}}$ and $\mE_{\mathrm{R}}$ denote the horizontal edges leaving the left boundary and entering the right boundary, respectively.
For $u\in G$, the single-edge operators in Definition~\ref{deff:gauge-vertex} give the two transversal gates
\begin{equation}
 L(u)=\prod_{e\in\mE_{\mathrm{L}}} L_e(u),\qquad R(X_3)=\prod_{e\in\mE_{\mathrm{R}}} R_e(X_3).
\end{equation}
Since $X_3^{-1}=X_3$, the right-boundary gate sends $\ket{g_e}$ to $\ket{g_eX_3}$ on each of its edges.

\begin{figure*}[!t]
\centering
\begin{tikzpicture}[x=.035\textwidth,y=.035\textwidth,every node/.style={font=\small},
  wall/.style={line width=.9pt,black!75},
  changed/.style={fill=MplBlue,draw=white,line width=.25pt},
  gate/.style={black,line width=1.5pt},
  dim/.style={{Bar[width=3pt]}-{Bar[width=3pt]},line width=.45pt}]
  \foreach \dx/\panel in {0/a,9.6/b,19.2/c}{
    \begin{scope}[shift={(\dx,0)}]
      \node at (-1,6.65) {(\panel)};
      \draw[lattice grid,step=1] (0,0) grid (6,6);
      \draw[wall] (0,0) -- (0,6) (6,0) -- (6,6);
    \end{scope}
  }
  \node[left] at (0,3) {$1$};
  \node[right] at (6,5.45) {$K$};
  \draw[line width=1.1pt,MplBlue,-{Stealth}] (0,0) -- (6,0);
  \draw[line width=1.1pt,MplRed,-{Stealth}] (6,0) -- node[right] {$k$} (6,4);
  \foreach \j in {0,...,6}{\fill (0,\j) circle (1.4pt);}
  \fill (6,0) circle (1.7pt) (6,4) circle (1.7pt);
  \node[below left,inner sep=1pt] at (0,0) {$o$};
  \node[right] at (6,0) {$g$};
  \node[right] at (6,4) {$gk$};
  \node at (3,-1.43) {$gK=gkK\quad(k\in K)$};
  \begin{scope}[shift={(9.6,0)}]
    \node[above] at (3,6.1) {$L(u)$};
    \foreach \j in {0,...,6}{
      \draw[gate] (0,\j) -- (1,\j);
      \foreach \i in {1,...,6}{\filldraw[changed] (\i,\j) circle (1.65pt);}
    }
    \node[fill=white,inner sep=2pt] at (3.5,3.5) {$uP_v$};
    \node[left] at (0,3) {$1$};
    \node[below] at (.5,-.1) {$\mE_{\mathrm{L}}$};
    \node at (3,-1.43) {$\ket{gK}_L\longmapsto\ket{ugK}_L$};
  \end{scope}
  \begin{scope}[shift={(19.2,0)}]
    \node[above] at (3,6.1) {$R(X_3)$};
    \path[hatched strip] (3.5,0) rectangle (6,6);
    \draw[lattice grid,step=1] (3.5,0) grid (6,6);
    \draw[wall] (6,0) -- (6,6);
    \draw[dashed,black!60] (.5,-.2) -- (.5,6.1);
    \foreach \j in {0,...,6}{
      \draw[gate] (5,\j) -- (6,\j);
      \filldraw[changed] (6,\j) circle (1.65pt);
    }
    \node[above] at (5.5,6.1) {$\mE_{\mathrm{R}}$};
    \node[fill=white,inner sep=1.5pt] at (1.98,3.5) {$P_v$};
    \node[anchor=west,inner sep=1.5pt] at (6.12,3) {$P_v X_3$};
    \draw[dim] (3.5,3.5) -- node[fill=white,inner sep=1pt] {$s$} (5.5,3.5);
    \draw[dim] (.5,-.5) -- node[fill=white,inner sep=1.5pt] {$L-1$} (5.5,-.5);
    \node at (3,-1.43) {$\ket{gK}_L\longmapsto\ket{X_3gK}_L$};
  \end{scope}
\end{tikzpicture}
\caption{Boundary conditions and transversal gates on the coset surface code~\cite{manjunath2026universalquantumcomputationgroup}.
(a) The vertex values are $1$ on the left and lie in the coset $gK$ on the right.
(b),(c) Blue dots mark vertices whose values change. Thick horizontal edges support the physical gates.
(b) $L(u)$ applies $\ket{g}\mapsto\ket{ug}$ to each edge in $\mE_{\mathrm{L}}$.
(c) $R(X_3)$ applies $\ket{g}\mapsto\ket{gX_3}$ to each edge in $\mE_{\mathrm{R}}$. The $s$-neighborhood of these edges (hatched) misses the midpoints of the leftmost horizontal edges (dashed line) for $L=6$ and $s=2$.}
\label{fig:csc-actions}
\end{figure*}

Replace $P_v$ by $uP_v$ at every vertex off the left boundary [Fig.~\ref{fig:csc-actions}(b)].
If both endpoints of $e\colon v\to w$ change, then $(uP_v)^{-1}uP_w=P_v^{-1}P_w=g_e$.
Only the edges leaving the left boundary change, from $g_e$ to $ug_e$.
This implements $L(u)$ and maps configurations labeled by $gK$ bijectively to those labeled by $ugK$.
Consequently,
\begin{equation}
 L(u)Jg\ket{000}=L(u)\ket{gK}_L=\ket{ugK}_L=Jug\ket{000},\qquad L(u)J=Ju.
 \label{eq:gsc-boundary}
\end{equation}
Taking $u=\mathrm{CCX}_{123}$ recovers the logical Toffoli gate.

The gate $X_1\,\mathrm{CCX}_{123}\,X_1$ flips qubit $3$ when the first two qubits are in $\ket{01}$, and $\mathrm{CCX}_{123}$ flips it when they are in $\ket{11}$.
Their product thus has only qubit $2$ as its control.
Interchanging qubits $1$ and $2$ gives the gate controlled by qubit $1$. We obtain
\begin{equation}
 \gc {\mathrm{CCX}_{123}}{X_1}=\mathrm{CX}_{23},\qquad
 \gc {\mathrm{CCX}_{123}}{X_2}=\mathrm{CX}_{13}.
 \label{eq:gsc-F}
\end{equation}
Thus both $\mathrm{CX}_{13}$ and $\mathrm{CX}_{23}$ belong to $G$.
For each such $u$, applying $\ket{g}\mapsto\ket{ug}$ in parallel on the edges in $\mE_{\mathrm{L}}$ implements $u$ at depth one by \cref{eq:gsc-boundary}.

The operator $X_3$ commutes with $X_1,X_2$ and $\mathrm{CCX}_{123}$, hence with all of $G$.
Replace $P_v$ by $P_vX_3$ only on the right boundary [Fig.~\ref{fig:csc-actions}(c)].
Vertical edges there retain their values $X_3g_eX_3=g_e$, while the incoming horizontal edges acquire values $g_eX_3$.
This implements $R(X_3)$ and sends $gK$ to $gX_3K=X_3gK$.
Hence
\begin{equation}
 R(X_3)Jg\ket{000}=R(X_3)\ket{gK}_L=\ket{X_3gK}_L=JX_3g\ket{000},\qquad R(X_3)J=JX_3.
\end{equation}
The two columns of edge midpoints have horizontal coordinates $1/2$ and $L-1/2$.
A pair of edges in the same row attains the minimum distance, so we obtain
\begin{equation}
 \operatorname{dist}(\mE_{\mathrm{L}},\mE_{\mathrm{R}})=L-1.
 \label{eq:gsc-sL}
\end{equation}

\subsection{CNOT direction and circuit depth}

In this subsection, we use the distance $L-1$ between the supports of the two transversal gates to bound the depth of $\mathrm{CX}_{31}$, $\mathrm{CX}_{32}$, and their product.
We apply \corr{scalar}(b) to the right-boundary implementation of $X_3$ and the left-boundary implementation of $\mathrm{CCX}_{123}$.

\begin{sthm}[Circuit depth of CNOT gates controlled by qubit $3$]
\label{thrm:gsc}
Any unitary preserving the coset surface code and implementing $\mathrm{CX}_{31}$, $\mathrm{CX}_{32}$, or their product has spread at least $L-1$.
Consequently, a circuit implementing any of these gates with gate diameter at most $r>0$ has depth
\begin{equation}
 h\ge\frac{L-1}{r}.
 \label{eq:gsc-depth}
\end{equation}
\end{sthm}

\begin{proof}
Suppose that a code-preserving unitary $U$ has spread $s<L-1$. Take $P_1=R(X_3)$ and $P_2=L(\mathrm{CCX}_{123})$.
By \cref{eq:gsc-sL},
\begin{equation}
 N_s(\supp P_1)\cap\supp P_2
 \subseteq N_s(\mE_{\mathrm{R}})\cap\mE_{\mathrm{L}}=\emptyset.
\end{equation}
Since the logical actions $X_3$ and $\mathrm{CCX}_{123}$ commute, \corr{scalar}(b) and \cref{eq:commuting-pair} give
\begin{equation}
 \gc{\overline U X_3\overline U^\dagger}{\mathrm{CCX}_{123}}=\gc{\gc{\overline U}{X_3}}{\mathrm{CCX}_{123}}=I.
\end{equation}

If $\overline U$ is $\mathrm{CX}_{31}$, $\mathrm{CX}_{32}$, or their product, conjugation maps $X_3$ to $X_1X_3$, $X_2X_3$, or $X_1X_2X_3$, respectively.
Each of these operators $A$ flips at least one of the first two bits, so $\mathrm{CCX}_{123}$ fixes $A\ket{110}$. Since $\mathrm{CCX}_{123}\ket{110}=\ket{111}$ and $A$ is unitary,
\begin{equation}
 \mathrm{CCX}_{123}\,A\ket{110}=A\ket{110}\ne A\ket{111}=A\,\mathrm{CCX}_{123}\ket{110}.
\end{equation}
Thus none of the three operators commutes with $\mathrm{CCX}_{123}$. Implementing any of the three gates therefore requires $s\ge L-1$.
Since $s\le hr$ by \lemm{spread}(c), \cref{eq:gsc-depth} follows.
\end{proof}

\end{document}